\documentclass[11pt]{article}

\usepackage[T1]{fontenc}
\usepackage[utf8]{inputenc}
\usepackage{amsmath,amssymb,amsthm}

\usepackage[margin=1in]{geometry}
\usepackage{changepage}
\usepackage{graphicx}
\usepackage{array}
\usepackage{booktabs}
\usepackage{xcolor}
\usepackage{pgfplots}
\usepackage{mathpazo}
\usepackage{tikz}
\usetikzlibrary{patterns,arrows.meta,pgfplots.patchplots,intersections,calc}
\usepgfplotslibrary{patchplots}
\pgfplotsset{width=9cm,compat=1.5.1}
\usepackage{diagbox}
\usepackage{subcaption}
\usepackage[colorlinks=true,linkcolor=blue,anchorcolor=blue,citecolor=red,urlcolor=magenta]{hyperref}
\hypersetup{
    pdftitle={Low-Schmidt-rank approximation of bipartite pure quantum states},
    pdfauthor={Nathaniel Johnston and Chi-Kwong Li}
}

\theoremstyle{plain}
\newtheorem{theorem}{Theorem}
\newtheorem{proposition}[theorem]{Proposition}
\newtheorem{lemma}[theorem]{Lemma}

\theoremstyle{definition}

\newtheorem{example}[theorem]{Example}

\newtheorem{problem}{Problem}

\theoremstyle{remark}

\DeclareMathOperator{\Tr}{Tr}
\DeclareMathOperator{\diag}{diag}
\DeclareMathOperator{\rank}{rank}

\DeclareMathOperator{\mat}{mat}

\newcommand{\bra}[1]{\langle #1 |}
\newcommand{\ket}[1]{| #1 \rangle}

\newcommand{\ketbra}[2]{| #1 \rangle\langle #2 |}
\newcommand{\normdist}[2]{\mathcal{D}_{#1}(#2)}

\newcommand{\defeq}{\stackrel{\smash{\textnormal{\tiny def}}}{=}}

\def\cD{{\mathcal D}}
\def\cM{{\mathcal M}}
\def\cS{{\mathcal S}}

\def\IR{{\mathbb R}}
\def\IRn{{\mathbb R}_{\geq 0}}
\def\IC{{\mathbb C}}

\def\bb{{\mathbf b}}
\def\ba{{\mathbf a}}
\def\bc{{\mathbf c}}
\def\bd{{\mathbf d}}

\def\bs{{\mathbf s}}

\def\bu{{\mathbf u}}
\def\bv{{\mathbf v}}
\def\bw{{\mathbf w}}
\def\bx{{\mathbf x}}
\def\by{{\mathbf y}}
\def\bz{{\mathbf z}}
\def\one{{\mathbf 1}}

\begin{document}

\title{Low-Schmidt-rank approximation of \\ bipartite pure quantum states}

\author{
	Nathaniel Johnston\thanks{Department of Mathematics \& Computer Science, Mount Allison University, Sackville, NB, Canada E4L 1E4}
    \quad and \quad Chi-Kwong Li\thanks{Department of Mathematics, The College of William and Mary, Williamsburg, VA, USA 23185}
}

\date{December 18, 2026}

\maketitle

\begin{abstract}
    Given a positive integer $r$ and a bipartite pure quantum state $\ket{v}$, we study the problem of approximating $\ket{v}$ as closely as possible by a pure state with Schmidt rank at most $r$. An optimal approximant is obtained by truncating and then renormalizing the Schmidt decomposition when $r = 1$ or when the norm used to measure distance is the Euclidean norm. We determine an optimal approximant (and show that it is much more complicated) for a wide range of additional locally unitarily invariant norms, including all $\ell_p$-norms and all Ky Fan norms of the state's Schmidt coefficients. We also investigate which bipartite pure states are farthest from the set of pure states of Schmidt rank at most $r$. For every Schatten norm, if $r$ is smaller than both local dimensions then every farthest state has equal nonzero Schmidt coefficients. On the other hand, for every positive integer $N$, there are local dimensions and values of $r$ and $k$ for which every farthest state in the Ky Fan $k$-norm has at least $N$ distinct Schmidt coefficients.\medskip

    \medskip
	
\end{abstract}

\section{Introduction}\label{sec:intro}

In quantum information theory, low-rank approximation problems are ubiquitous. For example, a density matrix represents a pure quantum state if and only if it has rank equal to $1$, and its rank more generally serves as a coarse proxy for how pure it is. Since pure quantum states are typically desired and are typically easier to work with \cite{Jae07,SKW18}, the problem of approximating a density matrix by a rank-one density matrix can be thought of as trying to find the nearest ``desirable'' density matrix. More generally, low-rank density matrices (not just rank-one density matrices) are also computationally simpler to work with \cite{EBA23,GS24,SSS25}. For this reason, it can be similarly useful to approximate a density matrix by the closest one with rank no larger than a given bound---a problem that was solved in \cite{EHC22,JL26}.

The Schmidt rank plays the analogous role for bipartite pure quantum states (unit vectors). Such a state has Schmidt rank $1$ if and only if it is separable, while larger Schmidt ranks serve as a coarse indication of how entangled the state is \cite{TH00}. The Euclidean distance from a pure state to the nearest separable pure state (or, rather, a monotone function of this distance) serves as an entanglement measure called the \emph{geometric measure of entanglement} \cite{Shi95,WG03}. Furthermore, the choice of norm here is not of much importance: standard low-rank approximation results \cite{Mir60} show that a closest separable pure state always comes from the dominant Schmidt vector, even if the Euclidean norm is replaced by another locally unitarily invariant norm.

The purpose of this paper is to explore how these approximation results generalize when the approximating state is allowed to have Schmidt rank at most a prescribed integer $r$ (rather than being forced to have Schmidt rank $1$). A key distinction from the low-rank approximation of density matrices studied in \cite{JL26} is the normalization constraint. In that setting, truncating the spectral decomposition and then adding a common scalar to the retained eigenvalues to restore trace $1$ gives an optimal approximation for every unitary similarity invariant norm. When approximating pure state vectors, however, normalization instead requires the sum of the squared Schmidt coefficients to equal $1$. We show that the optimal approximant then depends heavily on the norm being used, and the na\"ive normalized Schmidt truncation need not be optimal.

Despite this norm dependence, we establish a common structure for optimal approximants: for every locally unitarily invariant norm, an optimum can be obtained by retaining the leading $r$ Schmidt terms and adding nonnegative, non-increasing corrections to their coefficients. We then characterize the optimal corrections for the Schatten and Ky Fan families of norms \cite{Reu18}. For the Schatten $p$-norms with $2 < p < \infty$, a relatively simple nonlinear system of equations uniquely determines the optimal coefficients in a fixed leading Schmidt basis. When $1 < p < 2$, that same nonlinear system can have multiple (but only finitely many) solutions, and an optimal approximant is always among them. For the Ky Fan norms, we give an explicit finite family of candidates that always contains an optimal approximant.

We also investigate which pure states are farthest from the set of states with Schmidt rank at most $r$, which are the hardest to approximate in the given norm. When the corresponding distance measure is an entanglement monotone, this can be regarded as asking which states are maximally entangled under that monotone \cite{Reg18}. For the Schatten norms, when $r < \min\{m,n\}$ (where $m$ and $n$ are the local dimensions) we show that every farthest state has equal nonzero Schmidt coefficients, although the number of these coefficients can depend on the norm. For other locally unitarily invariant norms, the nonzero Schmidt coefficients of a farthest state need not all be equal. In fact, by varying the local dimensions, $r$, and $k$, we can force every farthest state in the Ky Fan $k$-norm to have arbitrarily many distinct Schmidt coefficients.

\subsection{Arrangement of the paper}\label{sec:arrangement}

We start in Section~\ref{sec:prelims} by introducing our notation and formal problem statements. Notation and basic mathematical conventions that we make use of are covered in Section~\ref{sec:notation}. We then state the two main approximation problems for bipartite pure states that we investigate in Section~\ref{sec:problem_first}. Subsections~\ref{sec:problem_first_approximate} and~\ref{sec:problem_hardest_to_approx_intro} are devoted to summaries of our main results on these problems. Section~\ref{sec:problem_refined} then demonstrates how to phrase our problems in two other equivalent ways---one in terms of matrix approximations, and one in terms of singular value/Schmidt coefficient approximations.

From there, we start proving our results. In Section~\ref{sec:basic}, we establish basic structural properties of optimal approximants that hold for every locally unitarily invariant norm. We then use these properties to obtain explicit solutions for the $\ell_1$-, $\ell_2$-, and $\ell_\infty$-norms of a bipartite pure state's Schmidt coefficients.

Sections~\ref{sec:schatten_p_large} and~\ref{sec:schatten_p_small} treat the $\ell_p$-norms for $2 < p < \infty$ and $1 < p < 2$, respectively. In the former case, we characterize the optimal coefficients by a system of equations with a unique solution. In the latter case, multiple solutions may occur, and we show how to narrow the optimal one down to one of just two choices (which can then simply be compared to each other). The more technical proof of this latter result, Theorem~\ref{thm:schatten_approx_psmall}, is deferred to the appendix. Section~\ref{sec:ky_fan} similarly treats the Ky Fan norms by reducing the approximation problem to a comparison of finitely many candidates.

Finally, Section~\ref{sec:farthest_from_lowrank} investigates which states are farthest from the set of states of Schmidt rank at most $r$. We first establish a restriction on the largest Schmidt coefficients of every farthest state when $r < \min\{m,n\}$, and give an example showing that its nonzero Schmidt coefficients need not all be equal. We then show that, under the same restriction on $r$, every farthest state for a Schatten norm has equal nonzero Schmidt coefficients, and we investigate how many of them there can be. We conclude by showing that, for the Ky Fan norms, the number of distinct nonzero Schmidt coefficients required of a farthest state can be arbitrarily large.

\section{Problem statement and preliminaries}\label{sec:prelims}

We now introduce the mathematical basics and formal statements of the problems that we will investigate, and also summarize our main results.

\subsection{Notation and mathematical basics}\label{sec:notation}

We briefly introduce our notation and the quantum information concepts used below. The interested reader is directed to standard textbooks like \cite{NC00,Wat18} for a more detailed introduction to the mathematics of quantum information theory.

For positive integers $m$ and $n$, and a pure quantum state (i.e., unit vector) $\ket{v} \in \IC^m \otimes \IC^n$, a \emph{Schmidt decomposition} of $\ket{v}$ is a formula of the form
\[
    \ket{v} = \sum_{j=1}^{\min\{m,n\}}\sigma_j(\ket{v}) \ket{x_j} \otimes \ket{y_j},
\]
where $\{\ket{x_j}\} \subset \IC^m$ and $\{\ket{y_j}\} \subset \IC^n$ are orthonormal sets and
\[
    \sigma_1(\ket{v}) \geq \sigma_2(\ket{v}) \geq \cdots \geq \sigma_{\min\{m,n\}}(\ket{v}) \geq 0
\]
are real numbers called the \emph{Schmidt coefficients} of $\ket{v}$. The Schmidt coefficients of a state are unique, and the number of them that are nonzero is called the \emph{Schmidt rank} of $\ket{v}$. The Schmidt decomposition and notation apply to arbitrary bipartite vectors (not just unit vectors); for pure states, the Schmidt coefficients satisfy $\sum_{j=1}^{\min\{m,n\}}\sigma_j(\ket{v})^2 = 1$. We take the convention that $\sigma_j(\ket{v}) = 0$ when $j > \min\{m,n\}$.

A norm $\|\cdot\| : \IC^m \otimes \IC^n \rightarrow \IR$ is called \emph{locally unitarily invariant (LUI)} if $\|(U \otimes W)\ket{v}\| = \|\ket{v}\|$ for all unitary matrices $U$ and $W$ acting on $\IC^m$ and $\IC^n$, respectively. The $\ell_2$ (i.e., Euclidean) norm $\|\cdot\|_2$ is one such norm (in fact, it is invariant under all unitary matrices, not just local ones). It is a standard fact \cite{Bha97} that a norm is locally unitarily invariant if and only if there is a \emph{symmetric gauge function} $f : \IR^{\min\{m,n\}} \rightarrow \IR$ (i.e., a norm invariant under permutations and sign changes of the coordinates) such that $\|\ket{v}\| = f(\sigma_1(\ket{v}), \sigma_2(\ket{v}), \ldots, \sigma_{\min\{m,n\}}(\ket{v}))$. For example, the $\ell_2$-norm $\|\cdot\|_2$ on $\IC^m \otimes \IC^n$ satisfies
\[
    \big\|\ket{v}\big\|_2 = \sqrt{\sum_{j=1}^{\min\{m,n\}} \sigma_j(\ket{v})^2}.
\]

Some of these facts may be a bit more familiar if they are written in matrix form instead of tensor form. There is a natural bijection called \emph{matricization} from $\IC^m \otimes \IC^n$ to $\cM_{m,n}(\IC)$ (the set of $m \times n$ complex matrices). Indeed, if we let $\{\ket{1}, \ket{2}, \ldots, \ket{m}\}$ denote the standard basis of $\IC^m$ (notice that we index starting at $1$, not $0$), then we define the linear bijection $\mat : \IC^m \otimes \IC^n \rightarrow \cM_{m,n}(\IC)$ by
\[
    \mat(\ket{i} \otimes \ket{j}) = \ketbra{i}{j}
\]
(where $\bra{j} := \ket{j}^*$ is the complex conjugate transpose of the column vector $\ket{j}$) and extending linearly.

With this bijection in mind, a pure quantum state $\ket{v} \in \IC^m \otimes \IC^n$ is naturally associated with a matrix $V := \mat(\ket{v}) \in \cM_{m,n}(\IC)$ that has \emph{Frobenius norm} equal to $1$:
\[
    \|V\|_{\textup{F}} := \sqrt{\sum_{j=1}^{\min\{m,n\}} \sigma_j(V)^2} = 1,
\]
where $\sigma_1(V) \geq \sigma_2(V) \geq \cdots \geq \sigma_{\min\{m,n\}}(V) \geq 0$ are the singular values of $V$ (as with Schmidt coefficients, we take the convention that $\sigma_j(V) = 0$ when $j > \min\{m,n\}$). We note that this apparent notational overlap with our notation for Schmidt coefficients is intentional: the singular values of $V$ are exactly the Schmidt coefficients of $\ket{v}$ (in fact, the Schmidt decomposition is just the singular value decomposition, written in tensor form). We emphasize that we \emph{always} sort the singular values of a matrix (and the Schmidt coefficients of a bipartite vector) in non-increasing order. For example, $\sigma_1(V)$ always refers to the largest singular value of $V$.

Under the identification of $\IC^m \otimes \IC^n$ and $\cM_{m,n}(\IC)$ described earlier, locally unitarily invariant norms on $\IC^m \otimes \IC^n$ correspond to \emph{unitarily invariant (UI)} norms on $\cM_{m,n}(\IC)$. That is, for any LUI norm $\|\cdot\|$ on $\IC^m \otimes \IC^n$, there exists a corresponding norm $\|\cdot\|$ on $\cM_{m,n}(\IC)$ with the property that $\|U\mat(\ket{v})W\| = \|\mat(\ket{v})\|$ for all unitary matrices $U$ and $W$ acting on $\IC^m$ and $\IC^n$, respectively (and all $\ket{v} \in \IC^m \otimes \IC^n$). For example, we already mentioned that the $\ell_2$-norm on $\IC^m \otimes \IC^n$ is associated with the Frobenius norm on $\cM_{m,n}(\IC)$: $\|\ket{v}\|_2 = \|\mat(\ket{v})\|_{\textup{F}}$.

We use bold lowercase letters like $\bv$ for vectors that don't represent pure quantum states. We denote the $n$-dimensional all-ones vector by $\one_n \in \IR^n$, omitting the subscript when the dimension is clear from context or unimportant. We use $v_j^\downarrow$ to denote the $j$-th largest entry of $\bv$, and for $\bv \in \IR^n$ we define $v_j = 0$ for $j > n$.

\subsection{Problem statements and summary of main results}\label{sec:problem_first}

The central problem that we are interested in is the following, which asks how to best approximate a given bipartite pure quantum state $\ket{v}$ by another one of small Schmidt rank:

\begin{problem}\label{prob:low_shmidt_rank_approx}
    Given positive integers $r \leq m,n$, a pure state $\ket{v} \in \IC^m \otimes \IC^n$, and a locally unitarily invariant norm $\|\cdot\| : \IC^m \otimes \IC^n \rightarrow \IR$, compute
    \[
        \normdist{r}{\ket{v}} \defeq \min_{\ket{w} \in \IC^m \otimes \IC^n}\Big\{ \big\| \ket{v} - \ket{w} \big\| : \|\ket{w}\|_2 = 1, \ \ket{w}\text{ has Schmidt rank at most }r \Big\}.
    \]
\end{problem}

We emphasize that there are many different locally unitarily invariant norms that can be used to measure $\big\| \ket{v} - \ket{w} \big\|$ in the definition of $\normdist{r}{\ket{v}}$. We will continue to use $\| \cdot \|$ when the norm being used is unspecified. However, it will be convenient for us to have some notation for the primary LUI norms that we will consider (for all of these norms, $1 \leq k \leq \min\{m,n\}$ is an integer and $p \in [1,\infty)$):
\begin{align*}
    \big\|\ket{v}\big\|_{\textup{Ky},k} \defeq \sum_{j=1}^{k}\sigma_j(\ket{v}) \qquad \text{and} \qquad \big\|\ket{v}\big\|_{\textup{Sch},p} \defeq \left(\sum_{j=1}^{\min\{m,n\}}\sigma_j(\ket{v})^p\right)^{1/p},
\end{align*}
with limits giving $\big\|\ket{v}\big\|_{\textup{Sch},\infty} \defeq \lim_{p\rightarrow\infty}\big\|\ket{v}\big\|_{\textup{Sch},p} = \sigma_1(\ket{v}) = \big\|\ket{v}\big\|_{\textup{Ky},1}$ as usual. We note that $\big\|\ket{v}\big\|_{\textup{Sch},2} = \big\|\ket{v}\big\|_2$ and $\big\|\ket{v}\big\|_{\textup{Sch},1} = \big\|\ket{v}\big\|_{\textup{Ky},\min\{m,n\}}$.

As a follow-up problem, we are also interested in determining which $\ket{v}$ is farthest from the set of states of Schmidt rank at most $r$ (i.e., which $\ket{v}$ is the hardest to approximate by states of Schmidt rank at most $r$).

\begin{problem}\label{prob:hardest_to_approximate}
    Given positive integers $r \leq m,n$ and a locally unitarily invariant norm $\|\cdot\| : \IC^m \otimes \IC^n \rightarrow \IR$, find the maximum possible value of $\normdist{r}{\ket{v}}$ subject to the constraint that $\ket{v} \in \IC^m \otimes \IC^n$ is a pure state.
\end{problem}

In this section, we state our main results on these problems. We will present some theorems that apply to all locally unitarily invariant norms, and then we will specialize to certain specific norms (and families of norms). Proofs of many of our results are quite technical and thus saved for later.

\subsubsection{Computing the best approximant (Problem~\ref{prob:low_shmidt_rank_approx})}\label{sec:problem_first_approximate}

To start, we note that if $r = 1$ then standard approximation results immediately imply that Problem~\ref{prob:low_shmidt_rank_approx} is solved by choosing $\ket{w}$ to be the dominant Schmidt vector of $\ket{v}$:

\begin{proposition}[Pure state version of Proposition~\ref{prop:r1_case_svd}]\label{prop:r1_case}
    Suppose $m$ and $n$ are positive integers, $\|\cdot\| : \IC^m \otimes \IC^n \rightarrow \IR$ is a locally unitarily invariant norm, and $\ket{v} \in \IC^m \otimes \IC^n$ is a pure state with Schmidt decomposition
    \[
        \ket{v} = \sum_{j=1}^{\min\{m,n\}}\sigma_j(\ket{v}) \ket{x_j} \otimes \ket{y_j}.
    \]
    Then $\normdist{1}{\ket{v}} = \big\| \ket{v} - \ket{x_1} \otimes \ket{y_1} \big\|$.
\end{proposition}

As a result of the above proposition, the difficult case of Problem~\ref{prob:low_shmidt_rank_approx} is when $r \geq 2$. While this problem is much harder and much more norm-dependent when $r \geq 2$, we will show that it is solved (regardless of $r$ and the locally unitarily invariant norm) by a $\ket{w}$ that has the same Schmidt vectors as $\ket{v}$, so it suffices to just consider the Schmidt coefficients of $\ket{v}$:

\begin{proposition}[Pure state version of Proposition~\ref{prop:just_sing_values}]\label{prop:just_schmidt_coeffs}
    Suppose $r\leq m,n$ are positive integers, $\|\cdot\| : \IC^m \otimes \IC^n \rightarrow \IR$ is a locally unitarily invariant norm, and $\ket{v} \in \IC^m \otimes \IC^n$ is a pure state with Schmidt decomposition
    \[
        \ket{v} = \sum_{j=1}^{\min\{m,n\}}\sigma_j(\ket{v}) \ket{x_j} \otimes \ket{y_j}.
    \]
    Then the minimum defining $\normdist{r}{\ket{v}}$ is attained by a pure state $\ket{w} \in \IC^m \otimes \IC^n$ with Schmidt decomposition of the form
    \[
        \ket{w} = \sum_{j=1}^{r}\sigma_j(\ket{w}) \ket{x_j} \otimes \ket{y_j}.
    \]
\end{proposition}

Beyond the observations of the above proposition, however, the optimal $\ket{w}$ depends heavily on the value of $r$ and the choice of locally unitarily invariant norm:

\begin{example}\label{exam:dim_3_diff_norms}
    Let $r = 2$ and consider the (maximally entangled) state $\ket{v} = \tfrac{1}{\sqrt{3}}\sum_{j=1}^3\ket{j} \otimes \ket{j} \in \IC^3 \otimes \IC^3$.
    
    If the approximation norm is the $\ell_2$-norm (i.e., $\|\cdot\|_{\textup{Sch},2}$) then, for any pure state $\ket{w} \in \IC^3 \otimes \IC^3$ with Schmidt coefficients $\sigma_1(\ket{w})  \geq \sigma_2(\ket{w}) \geq \sigma_3(\ket{w}) = 0$, we have
    \begin{align}\label{eq:Id_frob_min}
        \big\| \ket{v} - \ket{w} \big\|_{\textup{Sch},2} & \geq \sqrt{\left(\frac{1}{\sqrt{3}} - \sigma_1(\ket{w})\right)^2 + \left(\frac{1}{\sqrt{3}} - \sigma_2(\ket{w})\right)^2 + \frac{1}{3}},
    \end{align}
    with equality when $\ket{w} = \sum_{j=1}^2\sigma_j(\ket{w})\ket{j} \otimes \ket{j}$. If we use the constraint that $\sigma_1(\ket{w})^2 + \sigma_2(\ket{w})^2 = 1$ then the problem of minimizing the right-hand side of~\eqref{eq:Id_frob_min} becomes a one-variable optimization problem that can be solved via standard calculus techniques: the minimum value is
    \[
        \sqrt{2 - \frac{2\sqrt{6}}{3}},
    \]
    which is attained uniquely when $\sigma_1(\ket{w}) = \sigma_2(\ket{w}) = 1/\sqrt{2}$.

    On the other hand, if the approximation norm is the sum of the Schmidt coefficients (i.e., $\|\cdot\|_{\textup{Sch},1}$) then, for any pure state $\ket{w} \in \IC^3 \otimes \IC^3$ with Schmidt coefficients $\sigma_1(\ket{w})  \geq \sigma_2(\ket{w}) \geq \sigma_3(\ket{w}) = 0$, we have
    \begin{align}\label{eq:Id_trace_min}
        \big\| \ket{v} - \ket{w} \big\|_{\textup{Sch},1} & \geq \left|\frac{1}{\sqrt{3}} - \sigma_1(\ket{w})\right| + \left|\frac{1}{\sqrt{3}} - \sigma_2(\ket{w})\right| + \frac{1}{\sqrt{3}},
    \end{align}
    again with equality when $\ket{w} = \sum_{j=1}^2\sigma_j(\ket{w})\ket{j} \otimes \ket{j}$. Using the constraint $\sigma_1(\ket{w})^2 + \sigma_2(\ket{w})^2 = 1$ again reduces the problem of minimizing the right-hand side of~\eqref{eq:Id_trace_min} to a standard one-variable optimization problem: its minimum value is $\sqrt{6}/3$, which is attained uniquely when $\sigma_1(\ket{w}) = \sqrt{6}/3$ and $\sigma_2(\ket{w}) = 1/\sqrt{3}$.

    In particular, we see that there does not exist a single pure state $\ket{w}$ with Schmidt rank at most $2$ that minimizes $\| \ket{v} - \ket{w} \|$ for all locally unitarily invariant norms $\|\cdot\|$.
\end{example}

As a result of examples like the one above, we cannot expect a single approximant to be best for all locally unitarily invariant norms. However, we are able to obtain explicit (or at least mostly explicit) solutions when the locally unitarily invariant norm is a relatively simple function of the Schmidt coefficients. For example, the largest Schmidt coefficient, the sum of the Schmidt coefficients, and the $\ell_2$-norm admit the following solutions:

\begin{theorem}[Pure state version of Theorems~\ref{thm:frob_norm}, \ref{thm:trace_norm}, and~\ref{thm:op_norm}]\label{thm:op_norm_etc_intro}
    Suppose $r\leq m,n$ are positive integers and $\ket{v} \in \IC^m \otimes \IC^n$ is a pure state with Schmidt decomposition
    \[
        \ket{v} = \sum_{j=1}^{\min\{m,n\}}\sigma_j(\ket{v}) \ket{x_j} \otimes \ket{y_j}.
    \]
    \begin{itemize}
        \item If $\|\cdot\|=\|\cdot\|_{\textup{Sch},\infty}$ then $\normdist{r}{\ket{v}} = \max\{\sigma_{r+1}(\ket{v}),\gamma\}$, where $\gamma \geq 0$ is the unique solution of the equation $\sum_{j=1}^r (\sigma_j(\ket{v}) + \gamma)^2 = 1$. Furthermore,
        \[
            \ket{w} = \sum_{j=1}^{r}\big(\sigma_j(\ket{v}) + \gamma\big) \ket{x_j} \otimes \ket{y_j}
        \]
        is a best approximant of $\ket{v}$.

        \item If $\|\cdot\|=\|\cdot\|_{\textup{Sch},1}$ then $\normdist{r}{\ket{v}} = \sqrt{1 - \sum_{j=2}^r \sigma_j(\ket{v})^2} - \sigma_1(\ket{v}) + \sum_{j=r+1}^{\min\{m,n\}} \sigma_j(\ket{v})$. Furthermore,
        \[
            \ket{w} = \left(\sqrt{1 - \sum_{j=2}^r \sigma_j(\ket{v})^2}\right)\ket{x_1} \otimes \ket{y_1} + \sum_{j=2}^{r}\sigma_j(\ket{v}) \ket{x_j} \otimes \ket{y_j}
        \]
        is a best approximant of $\ket{v}$.

        \item If $\|\cdot\|=\|\cdot\|_{\textup{Sch},2}$ then $\normdist{r}{\ket{v}} = \sqrt{2 - 2\sqrt{\sum_{j=1}^r \sigma_j(\ket{v})^2}}$, and a best approximant of $\ket{v}$ is
        \[
            \ket{w} = \frac{1}{\sqrt{\sum_{j=1}^r \sigma_j(\ket{v})^2}}\left(\sum_{j=1}^{r}\sigma_j(\ket{v}) \ket{x_j} \otimes \ket{y_j}\right).
        \]
    \end{itemize}
\end{theorem}

We note that the $\ell_2$-norm formula in Theorem~\ref{thm:op_norm_etc_intro} follows immediately from the formula for the $s(r)$-norm in \cite[Theorem~3.3]{JK10}. We give a direct proof of it in Theorem~\ref{thm:frob_norm}. Also, the norms in Theorem~\ref{thm:op_norm_etc_intro} are all special cases of the $\ell_p$-norm of the vector of Schmidt coefficients. For other values of $p \in (1,\infty)$, the value of $\normdist{r}{\ket{v}}$ is much more complicated to compute:

\begin{theorem}[Pure state version of Theorems~\ref{thm:schatten_approx} and~\ref{thm:schatten_approx_psmall}]\label{thm:schatten_approx_intro}
    Suppose $r \leq m,n$ are positive integers, $p \in (1,\infty)$, $\|\cdot\| = \|\cdot\|_{\textup{Sch},p}$, and $\ket{v}, \ket{w} \in \IC^m \otimes \IC^n$ are pure states with Schmidt decompositions
    \[
        \ket{v} = \sum_{j=1}^{\min\{m,n\}}\sigma_j(\ket{v}) \ket{x_j} \otimes \ket{y_j} \qquad \text{and} \qquad \ket{w} = \sum_{j=1}^r \sigma_j(\ket{w}) \ket{x_j} \otimes \ket{y_j}.
    \]
    If $\normdist{r}{\ket{v}} = \big\| \ket{v} - \ket{w} \big\|_{\textup{Sch},p}$ then there exists a scalar $\mu \geq 0$ such that
    \begin{align}\label{eq:schatten_schmidt_intro}
        \sum_{j=1}^r \sigma_j(\ket{w})^2=1 \quad \text{and} \quad \sigma_j(\ket{w}) - \sigma_j(\ket{v}) = \big(\mu\sigma_j(\ket{w})\big)^{1/(p-1)}
        \quad (1\leq j\leq r).
    \end{align}
    Furthermore:
    \begin{itemize}
        \item If $p \in (2,\infty)$ then Equation~\eqref{eq:schatten_schmidt_intro} has a unique solution $(\mu, \sigma_1(\ket{w}), \ldots, \sigma_r(\ket{w}))$, and solving it gives a best approximant $\ket{w}$ of $\ket{v}$.

        \item If $p \in (1,2)$ then Equation~\eqref{eq:schatten_schmidt_intro} has at most $r$ solutions $(\mu, \sigma_1(\ket{w}), \ldots, \sigma_r(\ket{w}))$, and a best approximant $\ket{w}$ of $\ket{v}$ occurs when $\sigma_1(\ket{w}), \ldots, \sigma_r(\ket{w})$ are chosen according to either the largest or smallest value of $\mu$.
    \end{itemize}
\end{theorem}

In practice, Theorem~\ref{thm:schatten_approx_intro} can be implemented by first solving the system of equations~\eqref{eq:schatten_schmidt_intro} for $\mu$ and $\sigma_1(\ket{w}), \ldots, \sigma_r(\ket{w})$. If $2 < p < \infty$ then this solution is unique and (by choosing $\ket{w}$ to have the same Schmidt vectors as $\ket{v}$) gives a best approximant $\ket{w}$ of $\ket{v}$. On the other hand, if $1 < p < 2$ then there may be multiple solutions of the system of equations~\eqref{eq:schatten_schmidt_intro}: constructing the two pure states corresponding to the largest and smallest values of $\mu$, and then checking which is closer to $\ket{v}$, gives the best approximant.

One final special case that we resolve is when the locally unitarily invariant norm is the sum of the $k$ largest Schmidt coefficients. The $k = 1$ and $k = \min\{m,n\}$ cases of this norm were already covered by the first two bullet points of Theorem~\ref{thm:op_norm_etc_intro}. For other values of $k$, the answer is a bit more complicated:

\begin{theorem}[Pure state version of Theorem~\ref{thm:ky_fan_main}]\label{thm:ky_fan_approx_intro}
    Suppose $k,r \leq m,n$ are positive integers, $\|\cdot\| = \|\cdot\|_{\textup{Ky},k}$, and $\ket{v} \in \IC^m \otimes \IC^n$ is a pure state with Schmidt decomposition
    \[
        \ket{v} = \sum_{j=1}^{\min\{m,n\}}\sigma_j(\ket{v}) \ket{x_j} \otimes \ket{y_j}.
    \]
    Let $\gamma \geq 0$ be the unique solution of the equation $\sum_{j=1}^r (\sigma_j(\ket{v})+\gamma)^2 = 1$, and define
    \[
    	\Delta := \{0,\gamma\}\cup
        \Big\{\sigma_\ell(\ket{v}) : \ell \in \big\{\max\{r,k\}+1,\ldots,\min\{r+k-1,m,n\}\big\} \ \text{and} \ \sigma_\ell(\ket{v}) \leq \gamma \Big\}.
    \]
    Then the minimum that defines $\normdist{r}{\ket{v}}$ is attained, for some choice of $\delta \in \Delta$, by
    \begin{align*}
    	\ket{w_{\delta}} := \left(\sqrt{1-\sum_{j=2}^r(\sigma_j(\ket{v})+\delta)^2}\right)\ket{x_1} \otimes \ket{y_1} + \sum_{j=2}^{r}\big(\sigma_j(\ket{v}) + \delta\big) \ket{x_j} \otimes \ket{y_j}.
    \end{align*}
\end{theorem}

In particular, Theorem~\ref{thm:ky_fan_approx_intro} shows that this pure state approximation problem can be solved via a finite algorithm. An optimal approximant of $\ket{v} \in \IC^m \otimes \IC^n$ in the sum-of-$k$-largest-Schmidt-coefficients norm can always be found among at most $2 + \min\{r-1,k-1,m-r,m-k,n-r,n-k\}$ different pure states, so it suffices to just check which of them is closest to $\ket{v}$.

\subsubsection{The hardest-to-approximate pure state (Problem~\ref{prob:hardest_to_approximate})}\label{sec:problem_hardest_to_approx_intro}

We now summarize our main results on Problem~\ref{prob:hardest_to_approximate}, which asks for the hardest-to-approximate bipartite pure states in a given locally unitarily invariant norm (the only nontrivial case is when $r < \min\{m,n\}$, so we make that additional assumption here).

We show in Theorem~\ref{thm:schatten_farthest_psmall} that, for the Schatten $p$-norms $\big\|\ket{v}\big\|_{\textup{Sch},p}$ with $1 \leq p \leq 2$, an answer to this problem is given by the maximally entangled state
\[
    \ket{v} = \frac{1}{\sqrt{\min\{m,n\}}}\left(\sum_{j=1}^{\min\{m,n\}}\ket{j}\otimes\ket{j}\right).
\]
For $p = 2$ and $r = 1$, this recovers the familiar fact that the geometric measure of entanglement is maximized by a maximally entangled state \cite{Shi95}.

For $2 < p < \infty$, every farthest state has equal nonzero Schmidt coefficients, but its Schmidt rank lies in $\{r+1,\ldots,\min\{m,n\}\}$ and can depend on $p$ (see Theorem~\ref{thm:schatten_farthest_plarge} and Example~\ref{exam:schatten_farthest_inter_m}). For the norm $\|\cdot\|_{\textup{Sch},\infty}$, the maximum distance has the explicit form
\[
    \max_{\|\ket{v}\|_2=1}\big\{\normdist{r}{\ket{v}}\big\} = \max\left\{\frac{1}{\sqrt{r+1}},\frac{1}{\sqrt r}-\frac{1}{\sqrt{\min\{m,n\}}}\right\},
\]
and is attained by a state with either $r+1$ or $\min\{m,n\}$ equal nonzero Schmidt coefficients (see Theorem~\ref{thm:schatten_farthest_pinfty}).

For general locally unitarily invariant norms, we show in Theorem~\ref{thm:symmetric_gauge_flat_prefix} that every farthest state has its largest $r+1$ Schmidt coefficients equal to each other. However, Example~\ref{exam:non_flat_extreme} shows that its nonzero Schmidt coefficients need not all be equal. In fact, Theorem~\ref{thm:ky_fan_farthest_levels} shows that for every positive integer $N$ we can choose the local dimensions, $r$, and $k$ so that every farthest state in the Ky Fan $k$-norm has at least $N$ distinct nonzero Schmidt coefficients.

\subsection{Refined problem statements}\label{sec:problem_refined}

We now restate Problem~\ref{prob:low_shmidt_rank_approx} in two different ways so as to simplify our upcoming mathematical treatment of it. We start by noting that if we make the identification $\IC^m \otimes \IC^n \cong \cM_{m,n}(\IC)$ in the standard way, then Problem~\ref{prob:low_shmidt_rank_approx} can be reformulated as the following equivalent matrix approximation problem:

\begin{problem}\label{prob:low_rank_matrix}
    Given positive integers $r \leq m,n$, a matrix $V \in \cM_{m,n}(\IC)$ with $\|V\|_{\textup{F}} = 1$, and a unitarily invariant norm $\|\cdot\| : \cM_{m,n}(\IC) \rightarrow \IR$, compute
    \[
        \normdist{r}{V} \defeq \min_{W \in \cM_{m,n}(\IC)}\Big\{ \big\| V - W \big\| : \|W\|_{\textup{F}} = 1, \ \rank(W) \leq r\Big\}.
    \]
\end{problem}

The notation $\cD_r$ is perhaps a bit overloaded, since $\normdist{r}{\ket{v}}$ refers to the quantity defined in Problem~\ref{prob:low_shmidt_rank_approx}, whereas $\normdist{r}{V}$ refers to the quantity defined in Problem~\ref{prob:low_rank_matrix}. This is not a problem, since the argument of $\cD_r$ specifies what type of object is being approximated (a bipartite pure state or a matrix), so there is no chance for confusion about which problem is being considered. We will overload this notation even more shortly when we state Problem~\ref{prob:sing_values_minimize}.

While low-rank matrix approximation problems like these are well studied \cite{EY36,Mir60,Bha97}, we emphasize that the constraint that the approximant have Frobenius norm one prevents a direct application of the Eckart--Young--Mirsky theorem.

\begin{proposition}\label{prop:r1_case_svd}
    Suppose $m$ and $n$ are positive integers, $\|\cdot\| : \cM_{m,n}(\IC) \rightarrow \IR$ is a unitarily invariant norm, and $V \in \cM_{m,n}(\IC)$ has $\|V\|_{\textup{F}}=1$ and singular value decomposition
    \[
        V = \sum_{j=1}^{\min\{m,n\}}\sigma_j(V) \ketbra{x_j}{y_j}.
    \]
    Then $\normdist{1}{V} = \big\| V - \ketbra{x_1}{y_1} \big\|$.
\end{proposition}

\begin{proof}
    Every $W$ with $\rank(W) = 1$ and $\|W\|_{\textup{F}} = 1$ has just one nonzero singular value, and it is equal to $1$. It thus follows from the singular value inequality of Mirsky \cite[Theorem~5]{Mir60}, in its rectangular form \cite[Theorem~7.4.9.1]{HJ13}, that
    \[
        \| V - W \| \geq \| \diag(\sigma(V) - \sigma(W)) \|,
    \]
    where $\sigma(V)$ and $\sigma(W) = (1,0,\ldots,0)$ are the vectors of singular values of $V$ and $W$, respectively, sorted in non-increasing order, and $\diag(\sigma(V) - \sigma(W))$ is a (possibly rectangular, with rows or columns outside of the central square equal to $0$) diagonal matrix with the indicated values on its diagonal. By unitary invariance, choosing $W = \ketbra{x_1}{y_1}$ attains this lower bound.
\end{proof}

For example, if we did not have the constraint that $\|W\|_{\textup{F}} = 1$ in Problem~\ref{prob:low_rank_matrix}, then the Eckart--Young--Mirsky theorem would tell us that the optimal $W$ is obtained by truncating the singular value decomposition of $V$ after the $r$ largest singular values \cite{Mir60}. Similarly, if $V$ and $W$ were both required to be positive semidefinite and the constraints $\|V\|_{\textup{F}} = \|W\|_{\textup{F}} = 1$ were replaced by $\Tr(V) = \Tr(W) = 1$, then the results of \cite{JL26} would tell us that the optimal $W$ is obtained by truncating the singular value decomposition of $V$ and then adding a common scalar to those largest singular values to bring the trace back up to $1$. In these two well-understood low-rank matrix approximation problems, there is a common optimal $W$ for all unitarily invariant norms. By contrast, Example~\ref{exam:dim_3_diff_norms} shows that in Problem~\ref{prob:low_rank_matrix}, the optimal $W$ can depend on the choice of unitarily invariant norm.

In spite of the norm-dependent nature of Problems~\ref{prob:low_shmidt_rank_approx} and~\ref{prob:low_rank_matrix}, there is still a lot that can be said in general. For example, we start by noting that the minimum error in Problem~\ref{prob:low_rank_matrix} depends only on the singular values of $V$, not its singular vectors (equivalently, the minimum error in Problem~\ref{prob:low_shmidt_rank_approx} depends only on the Schmidt coefficients of $\ket{v}$, not its Schmidt vectors). Moreover, an optimal approximant can be chosen with the same singular vectors as $V$.

\begin{proposition}\label{prop:just_sing_values}
    Suppose $r \leq m,n$ are positive integers, $V \in \cM_{m,n}(\IC)$ has $\|V\|_{\textup{F}} = 1$, and $\|\cdot\| : \cM_{m,n}(\IC) \rightarrow \IR$ is a unitarily invariant norm. Write the singular value decomposition of $V$ as
    \[
        V = \sum_{j=1}^{\min\{m,n\}} \sigma_j(V) \ketbra{y_j}{z_j}.
    \]
    Then $\normdist{r}{V}$ is attained by a matrix $W$ with singular value decomposition of the form
    \[
        W = \sum_{j=1}^r \sigma_j(W) \ketbra{y_j}{z_j}.
    \]
\end{proposition}

\begin{proof}
    This follows from the fact (see \cite[Theorem~7.4.9.1]{HJ13} and \cite{LT87}) that, for any $W \in \cM_{m,n}(\IC)$ with $\rank(W) \leq r$, we have
    \[
        \| V - W \| \geq \big\| \diag(\sigma(V) - \sigma(W)) \big\|,
    \]
    where $\sigma(V)$ and $\sigma(W)$ are the vectors of singular values of $V$ and $W$, respectively, sorted in non-increasing order. By unitary invariance, choosing $W$ to have the same singular vectors as $V$ is optimal.
\end{proof}

In particular, Proposition~\ref{prop:just_sing_values} tells us that, to solve Problems~\ref{prob:low_shmidt_rank_approx} and~\ref{prob:low_rank_matrix}, it suffices to solve the following minimization problem (here, $\bv$ and $\bw$ are the vectors containing the singular values of $V$ and $W$, respectively):

\begin{problem}\label{prob:sing_values_minimize}
    Given positive integers $r \leq n$, a vector $\bv \in \IRn^n$ with $\|\bv\|_2 = 1$, and a symmetric gauge function $f : \IR^n \rightarrow \IR$, compute
    \[
        \normdist{r}{\bv} \defeq \min_{\bw \in \IRn^n}\big\{ f(\bv - \bw) : \|\bw\|_2 = 1, \ \bw\text{ has at most $r$ nonzero entries}\big\}.
    \]
\end{problem}

Given integers $1\leq r\leq n$, we use $\cS_r \subseteq \IRn^n$ to denote the set of vectors $\bw$ with $\|\bw\|_2 = 1$ and at most $r$ nonzero entries, so that
\[
    \normdist{r}{\bv} = \min_{\bw \in \cS_r}\big\{ f(\bv - \bw) \big\}.
\] 

From Section~\ref{sec:basic} onward, we work in this coefficient-vector formulation of Problem~\ref{prob:sing_values_minimize}. Proposition~\ref{prop:just_sing_values} can then be used to translate our results into matrix approximation results, and matricization gives the corresponding pure-state results. The notation $\normdist{r}{\bv}$ suppresses the dependence on the approximation norm (symmetric gauge function), but if the choice of norm is important then it will be specified in the surrounding text.

Table~\ref{tab:compare_three_norm_families} summarizes the correspondence between the three formulations. For vectors, $\|\bv\|_p$ denotes the usual $\ell_p$-norm and $\|\bv\|_{(k)}$ denotes the sum of the $k$ largest absolute entries. For matrices, $\|V\|_p$ denotes the Schatten $p$-norm and $\|V\|_{(k)}$ the Ky Fan $k$-norm. In particular, $\|V\|_1$, $\|V\|_2=\|V\|_{\textup{F}}$, and $\|V\|_\infty$ are the trace, Frobenius, and operator norms, respectively.

\begin{table}[!htb]
    \centering
    \small
    \renewcommand{\arraystretch}{1.15}
    \begin{tabular}{@{}>{\raggedright\arraybackslash}p{0.4\textwidth}>{\raggedright\arraybackslash}p{0.25\textwidth}>{\raggedright\arraybackslash}p{0.29\textwidth}@{}}\toprule
        LUI norm on $\IC^m \otimes \IC^n$ & UI norm on $\cM_{m,n}(\IC)$ & norm on $\IR^{\min\{m,n\}}$ \\\midrule
        general LUI norm\newline $\big\|\ket{v}\big\|$ & general UI norm\newline $\|V\|$ & symmetric gauge function\newline $f(\bv)$ \\
        \addlinespace
        sum of Schmidt coefficients\newline $\big\|\ket{v}\big\|_{\textup{Sch},1}$ & trace norm\newline $\|V\|_1$ & $\ell_1$-norm\newline $\|\bv\|_1$ \\
        \addlinespace
        Euclidean norm\newline $\big\|\ket{v}\big\|_2=\big\|\ket{v}\big\|_{\textup{Sch},2}$ & Frobenius norm\newline $\|V\|_{\textup{F}}=\|V\|_2$ & $\ell_2$-norm\newline $\|\bv\|_2$ \\
        \addlinespace
        largest Schmidt coefficient\newline $\big\|\ket{v}\big\|_{\textup{Sch},\infty}=\big\|\ket{v}\big\|_{\textup{Ky},1}$ & operator norm\newline $\|V\|_\infty=\|V\|_{(1)}$ & $\ell_\infty$-norm\newline $\|\bv\|_\infty=\|\bv\|_{(1)}$ \\
        \addlinespace
        $\ell_p$-norm of Schmidt coefficients\newline $\big\|\ket{v}\big\|_{\textup{Sch},p}$ & Schatten $p$-norm\newline $\|V\|_p$ & $\ell_p$-norm\newline $\|\bv\|_p$ \\
        \addlinespace
        sum of $k$ largest Schmidt coefficients\newline $\big\|\ket{v}\big\|_{\textup{Ky},k}$ & Ky Fan $k$-norm\newline $\|V\|_{(k)}$ & vector Ky Fan $k$-norm\newline $\|\bv\|_{(k)}$ \\
        \bottomrule
    \end{tabular}
    \caption{A summary of how some common unitarily invariant norms on $\cM_{m,n}(\IC)$ correspond to locally unitarily invariant norms on $\IC^m \otimes \IC^n$ and symmetric gauge functions (norms) on the vector of singular values in $\IR^{\min\{m,n\}}$.}\label{tab:compare_three_norm_families}
\end{table}

\section{Some basic results}\label{sec:basic}

We now present our first results on Problem~\ref{prob:sing_values_minimize}. To start, we show that an optimal approximant can be obtained by retaining the first $r$ entries of a non-increasing input vector and adding nonnegative, non-increasing corrections:

\begin{theorem}\label{thm:sing_val_restrictions}
    Suppose $r \leq n$ are positive integers, $\bv \in \IRn^n$ has $\|\bv\|_2 = 1$ and $v_1 \geq v_2 \geq \cdots \geq v_n$, and $f : \IR^n \rightarrow \IR$ is a symmetric gauge function. Then there exists a vector $\bw = (w_1, w_2, \ldots, w_r, 0, \ldots, 0) \in \cS_r$ such that
    \[
        \normdist{r}{\bv} = f(\bv-\bw) \qquad \text{and} \qquad w_1-v_1 \geq w_2-v_2 \geq \cdots \geq w_r-v_r \geq 0.
    \]
\end{theorem}

\begin{proof}
    Let $\ba=(v_1,v_2,\ldots,v_r)$ and $\bb=(v_{r+1},v_{r+2},\ldots,v_n)$. If $\|\ba\|_2 = 1$ then the result is trivial, so we assume that $\|\ba\|_2 < 1$. We will use concatenation notation like $f(\ba,\bb)$ to denote $f(\bv)$.

    By Proposition~\ref{prop:just_sing_values}, a minimizer can be chosen in the form $(\bu,\mathbf{0})$ with $\bu \in \IRn^r$ and $\|\bu\|_2 = 1$. For $1\leq j\leq r$, define
    \[
        z_j = \max\{u_j - a_j,0\}.
    \]
    Since $\ba + \bz \geq \bu$ coordinatewise, $\|\ba+\bz\|_2 \geq 1$. By continuity, there exists $t \in (0,1]$ such that $\|\ba+t\bz\|_2 = 1$. Furthermore, for all $1\leq j\leq r$ we have
    \[
        0\leq tz_j \leq |u_j-a_j|.
    \]
    The Ky Fan dominance theorem \cite[Theorem~IV.2.2]{Bha97} tells us that symmetric gauge functions are monotone under coordinatewise comparison of nonnegative vectors. It follows that
    \[
        f(t\bz,\bb) \leq f(|\bu-\ba|,\bb),
    \]
    so $(\ba+t\bz,\mathbf{0})$ is also a minimizer.

    Let $\bc$ equal $t\bz$, but with its entries sorted in non-increasing order. Then the rearrangement inequality tells us that $\ba \cdot \bc \geq \ba \cdot (t\bz)$, while $\|\bc\|_2 = \|t\bz\|_2$, so $\|\ba + \bc\|_2 \geq 1$. Choose (again, via continuity) $s \in (0,1]$ so that $\|\ba+s\bc\|_2 = 1$. Then
    \[
        f(s\bc,\bb) \leq f(\bc,\bb) = f(t\bz,\bb).
    \]
    Thus $\bw = (\ba+s\bc,\mathbf{0}) \in \cS_r$ is also a minimizer, and it satisfies all of the requirements of the theorem.
\end{proof}

As a result of Theorem~\ref{thm:sing_val_restrictions}, for a non-increasing input vector $\bv \in \IRn^n$, Problem~\ref{prob:sing_values_minimize} reduces to computing
\begin{align}\label{eq:prob4_correction_version}
    \normdist{r}{\bv} = \min_{x_1 \geq x_2 \geq \cdots \geq x_r \geq 0}\left\{ f(x_1,x_2,\ldots,x_r,v_{r+1},v_{r+2},\ldots,v_n) : \sum_{j=1}^r(v_j+x_j)^2=1 \right\}.
\end{align}
The remaining task (and the part of the problem that depends on the choice of symmetric gauge function) is to determine the optimal corrections $x_1, x_2, \ldots, x_r$.

\subsection{The \texorpdfstring{$\boldsymbol{\ell_1}$}{1}-, \texorpdfstring{$\boldsymbol{\ell_2}$}{2}-, and \texorpdfstring{$\boldsymbol{\ell_\infty}$}{infinity}-norms}\label{sec:op_frob_tr}

Problem~\ref{prob:sing_values_minimize} admits explicit solutions for the $\ell_1$-, $\ell_2$-, and $\ell_\infty$-norms. We start with the $\ell_2$-norm.

\begin{theorem}\label{thm:frob_norm}
    Suppose $r \leq n$ are positive integers and $\bv \in \IRn^n$ has $\|\bv\|_2 = 1$ and $v_1 \geq \cdots \geq v_n$. For the $\ell_2$-norm,
    \begin{align}\label{eq:2norm_min}
        \normdist{r}{\bv} = \sqrt{2 - 2\sqrt{\sum_{j=1}^r v_j^2}},
    \end{align}
    and $\bw = \big(v_1, \ldots, v_r,0,\ldots,0\big) / \sqrt{\sum_{j=1}^r v_j^2}$ is the unique minimizer that is sorted in non-increasing order.
\end{theorem}

\begin{proof}
    Since $\|\bv\|_2=\|\bw\|_2=1$, we have $\|\bv-\bw\|_2^2=2-2\bv\cdot\bw$. If $I$ is the support of $\bw\in\cS_r$, the Cauchy--Schwarz inequality gives
    \[
        \bv\cdot\bw = \sum_{j\in I}v_jw_j \leq \sqrt{\sum_{j\in I}v_j^2} \leq \sqrt{\sum_{j=1}^r v_j^2}.
    \]
    The stated vector attains both bounds, proving~\eqref{eq:2norm_min}. Equality requires a support $I$ that maximizes $\sum_{j\in I}v_j^2$, with $w_j=v_j/\sqrt{\sum_{i\in I}v_i^2}$ on $I$ and $w_j=0$ elsewhere. Thus the sorted minimizer is unique, while ties among the entries of $\bv$ at the truncation point may give additional minimizers on different supports.
\end{proof}

In other words, normalized truncation solves Problem~\ref{prob:sing_values_minimize} for the $\ell_2$-norm. We next consider the $\ell_1$-norm, for which the entire normalization correction can be placed in the first coordinate (in the notation of Equation~\eqref{eq:prob4_correction_version}, we can choose $x_2 = \cdots = x_r = 0$).

\begin{theorem}\label{thm:trace_norm}
    Suppose $r \leq n$ are positive integers and $\bv \in \IRn^n$ has $\|\bv\|_2 = 1$ and $v_1 \geq \cdots \geq v_n$. For the $\ell_1$-norm,
    \[
        \normdist{r}{\bv} = \sqrt{1 - \sum_{j=2}^r v_j^2} - v_1 + \sum_{j=r+1}^n v_j,
    \]
    and the minimum is attained by $\bw = \left(\sqrt{1 - \sum_{j=2}^r v_j^2}, v_2, \ldots, v_r,0,\ldots,0\right)$. Furthermore, $\bw$ is the unique minimizer that is sorted in non-increasing order.
\end{theorem}

\begin{proof}
    The cases when $r = n$ or $\bv \in \cS_r$ are straightforward, so assume from now on that $r < n$ and $\bv \notin \cS_r$. It is straightforward to show that the given vector $\bw$ has
    \[
        \normdist{r}{\bv} \leq \|\bv - \bw\|_1 = \sqrt{1 - \sum_{j=2}^r v_j^2} - v_1 + \sum_{j=r+1}^n v_j,
    \]
    so it suffices to show that $\normdist{r}{\bv}$ is no smaller than the right-hand side.
    
    Write $\ba=(v_1,\ldots,v_r)$. By Theorem~\ref{thm:sing_val_restrictions}, an optimal vector can be chosen to have the form $(\ba+\bx, \mathbf{0})$ with $\bx \geq \mathbf{0}$ entrywise. Define $s := \sum_{j=1}^r x_j$. Normalization gives
    \begin{align}\label{eq:one_norm_ineq_proof}
        1 = \|\ba+\bx\|_2^2 = \|\ba\|_2^2 + 2\ba\cdot\bx + \|\bx\|_2^2 \leq \|\ba\|_2^2 + 2v_1s + s^2.
    \end{align}
    Solving this inequality for $s \geq 0$ gives
    \[
        s \geq \sqrt{1-\sum_{j=2}^r v_j^2} - v_1.
    \]
    Since $\|\bv - (\ba+\bx,\mathbf{0})\|_1 = s + \sum_{j=r+1}^n v_j$, we get exactly the desired bound on $\normdist{r}{\bv}$.

    For uniqueness among sorted minimizers, we claim that every sorted minimizer $\bw$ is supported on the first $r$ coordinates and must satisfy $w_j \geq v_j$ there. To see this, notice that if $w_j < v_j$ for some $1 \leq j \leq r$ then the construction in the proof of Theorem~\ref{thm:sing_val_restrictions} strictly decreases the $\ell_1$-distance. Equality in Inequality~\eqref{eq:one_norm_ineq_proof} then requires there to be exactly one index $j$ for which $x_j \neq 0$, and it must be such that $v_j = v_1$. Sorting forces $j = 1$, proving uniqueness.
\end{proof}

The sorting qualification is needed for the uniqueness statements in both Theorems~\ref{thm:frob_norm} and~\ref{thm:trace_norm}. For example, if $\bv=(1,1,1)/\sqrt3$ and $r=1$, each of the three standard basis vectors is optimal for both norms. Only $(1,0,0)$ is sorted in non-increasing order.

\begin{theorem}\label{thm:op_norm}
    Suppose $r \leq n$ are positive integers and $\bv \in \IRn^n$ has $\|\bv\|_2 = 1$ and $v_1 \geq \cdots \geq v_n$. For the $\ell_\infty$-norm,
    \[
        \normdist{r}{\bv} = \max\{v_{r+1},\gamma\},
    \]
    where $\gamma \geq 0$ is the unique solution of the equation $\sum_{j=1}^r (v_j+\gamma)^2 = 1$. Explicitly,
    \begin{align}\label{eq:gamma_op_norm}
        \gamma = \frac{\sqrt{\left(\sum_{j=1}^r v_j\right)^2 + r\left(1 - \sum_{j=1}^r v_j^2\right)} - \sum_{j=1}^r v_j}{r}.
    \end{align}
    Furthermore, the minimum is attained by $\bw = \big(v_1 + \gamma, v_2 + \gamma, \ldots, v_r + \gamma,0,\ldots,0\big)$.
\end{theorem}

\begin{proof}
    Solving $\sum_{j=1}^r(v_j+\gamma)^2=1$ gives~\eqref{eq:gamma_op_norm}, and the stated vector has distance $\max\{v_{r+1},\gamma\}$. For the reverse bound, Theorem~\ref{thm:sing_val_restrictions} supplies an optimal vector with corrections $x_j=w_j-v_j\geq0$ for $1\leq j\leq r$. Put $t=\max_{1\leq j\leq r}\{x_j\}$. Then
    \[
        1 = \sum_{j=1}^r(v_j+x_j)^2 \leq \sum_{j=1}^r(v_j+t)^2.
    \]
    Monotonicity in $t\geq0$ gives $t\geq\gamma$. Thus the distance is at least $\max\{\gamma,v_{r+1}\}$, as required.
\end{proof}

We note that, unlike the $\ell_2$-norm result of Theorem~\ref{thm:frob_norm} and the $\ell_1$-norm result of Theorem~\ref{thm:trace_norm}, the minimizer $\bw$ in Theorem~\ref{thm:op_norm} need not be unique, even up to permutation of its entries. For example, if we let $r = 2$ and return to the vector of Schmidt coefficients $\bv = (1,1,1)/\sqrt{3}$ from Example~\ref{exam:dim_3_diff_norms}, it is straightforward to show that for the $\ell_\infty$-norm we have $\normdist{2}{\bv} = 1/\sqrt{3}$, and this minimum value is attained by \emph{every} vector $\bw \in \cS_2$.

Other symmetric gauge functions are more difficult to handle than the $\ell_1$-, $\ell_2$-, and $\ell_\infty$-norms, and will require extra care.

\section{The \texorpdfstring{$\boldsymbol{\ell_p}$}{p}-norms for \texorpdfstring{$\boldsymbol{2<p<\infty}$}{2 < p < infinity}}\label{sec:schatten_p_large}

The $\ell_p$-norms for $p=1$, $p=2$, and $p=\infty$ were treated in Section~\ref{sec:op_frob_tr}. We now consider the case when $p \in (2,\infty)$.

\begin{theorem}\label{thm:schatten_approx}
    Suppose $r \leq n$ are positive integers, $p \in (2,\infty)$, and $\bv \in \IRn^n$ has $\|\bv\|_2 = 1$ and $v_1 \geq v_2 \geq \cdots \geq v_n$. Then there exists a unique scalar $\mu \geq 0$ and a unique vector $\bw = (w_1,\ldots,w_r,0,\ldots,0)$ with $w_1 \geq w_2 \geq \cdots \geq w_r \geq 0$ such that
    \begin{align}\label{eq:schatten_p_nonlinear_equation}
        \|\bw\|_2 = 1 \quad \text{and} \quad w_j - v_j = \big(\mu w_j\big)^{1/(p-1)} \ \ \text{for all} \ \ j \in \{1,2,\ldots,r\}.
    \end{align}
    Furthermore, this $\bw$ is the unique sorted vector that attains $\normdist{r}{\bv}$ for the $\ell_p$-norm. It is also the unique minimizer among vectors supported on the first $r$ coordinates.
\end{theorem}

\begin{proof}
    If $v_{r+1} = 0$ then $\sum_{j=1}^r v_j^2 = 1$ and the result is trivial, so we assume that $v_{r+1} > 0$. Theorem~\ref{thm:sing_val_restrictions} shows that
    \begin{align}\label{eq:schatten_reduced_min}
        \normdist{r}{\bv}^p = \min_{\bw \in \IRn^r}\left\{\sum_{j=1}^r(w_j-v_j)^p+\sum_{j=r+1}^n v_j^p : \|\bw\|_2 = 1, \ w_j \geq v_j \ \text{for all} \ j \in \{1,2,\ldots,r\} \right\}.
    \end{align}
    In fact, the proof of Theorem~\ref{thm:sing_val_restrictions} shows that \emph{every} minimizer $\bw$ supported on the first $r$ coordinates satisfies $w_j \geq v_j$.

    Set $s_j := w_j^2$ and define
    \begin{align*}
        \phi_j(s) & := (\sqrt{s}-v_j)^p \quad \text{for $s \geq v_j^2$, \quad and}\\
        \Delta & := \left\{ \bs\in\IRn^r : \sum_{j=1}^r s_j = 1,\ s_j \geq v_j^2 \ \text{for all} \ j \in \{1,2,\ldots,r\} \right\}.
    \end{align*}
    For $s > v_j^2$, we have
    \begin{align}\label{eq:phi_deriv_formulas}
        \phi_j^\prime(s) = \frac{p(\sqrt{s}-v_j)^{p-1}}{2\sqrt{s}} \quad \text{and} \quad \phi_j^{\prime\prime}(s) = \frac{p(\sqrt{s}-v_j)^{p-2}\big(v_j+(p-2)\sqrt{s}\big)}{4s^{3/2}} > 0.
    \end{align}
    It follows that $\Phi(\bs) := \sum_{j=1}^r\phi_j(s_j)$ is strictly convex on the compact convex set $\Delta$ and thus has a unique minimizer.

    We claim that this minimizer has $s_j > v_j^2$ for every $j \in \{1,2,\ldots,r\}$. To see this, notice that if $s_j = v_j^2$ then some $s_\ell > v_\ell^2$ because $\sum_{i=1}^r v_i^2 < 1$. Adding a small amount to $s_j$ while decreasing the same amount from $s_\ell$ has directional derivative
    \[
        \phi_j^\prime(v_j^2) - \phi_\ell^\prime(s_\ell) = -\phi_\ell^\prime(s_\ell) < 0,
    \]
    which contradicts optimality. Lagrange multipliers thus give a common $\lambda > 0$ for which $\phi_j^\prime(s_j) = \lambda$ for all $j \in \{1,2,\ldots,r\}$. Setting $\mu := 2\lambda/p$ yields Equation~\eqref{eq:schatten_p_nonlinear_equation}.

    Conversely, every nonnegative solution $\bw$ of Equation~\eqref{eq:schatten_p_nonlinear_equation} has $\mu > 0$ and $w_j > v_j$, and satisfies $\phi_j^\prime(s_j) = p\mu/2$ for all $j \in \{1,2,\ldots,r\}$ (where $s_j = w_j^2$). Strict convexity therefore makes $\bs$, and hence $\bw$, unique, and the equations then determine $\mu$ uniquely. Theorem~\ref{thm:sing_val_restrictions} guarantees that there is a sorted minimizer, so this unique minimizer must be sorted, which completes the proof.
\end{proof}

\section{The \texorpdfstring{$\boldsymbol{\ell_p}$}{p}-norms for \texorpdfstring{$\boldsymbol{1<p<2}$}{1 < p < 2}}\label{sec:schatten_p_small}

Extending Theorem~\ref{thm:schatten_approx} to $p \in (1,2)$ is tricky, since the system of equations~\eqref{eq:schatten_p_nonlinear_equation} can have more than one solution, as the following example illustrates.

\begin{example}\label{exam:p_32_nonunique}
    Let $p = 3/2$, $r = 2$, and $\bv = \one_{16}/4 \in \IRn^{16}$. It is straightforward to verify that both
    \begin{align*}
        \mu_1 & = \sqrt{\sqrt{2} - \frac{1}{2}}, & \bw_1 & = \left(\frac{1}{\sqrt{2}}, \frac{1}{\sqrt{2}}, 0, \ldots, 0\right), \quad \text{and} \\
        \mu_2 & = \frac{\sqrt{\sqrt{17} - 1}}{2}, & \bw_2 & = \left(\frac{2 + \sqrt{5 - \sqrt{17}}}{\sqrt{17} - 1}, \frac{2 - \sqrt{5 - \sqrt{17}}}{\sqrt{17} - 1}, 0, \ldots, 0\right)
    \end{align*}
    solve the system of equations~\eqref{eq:schatten_p_nonlinear_equation}. However, only $\bw_2$ (not $\bw_1$) is a best approximant of $\bv$ in the $\ell_{3/2}$-norm, since
    \begin{align*}
        \|\bv - \bw_1\|_{3/2}^{3/2} & = \frac{7}{4} + \frac{\sqrt{22\sqrt{2} - 25}}{4} \approx 2.368097 \quad \text{and} \\
        \|\bv - \bw_2\|_{3/2}^{3/2} & = \frac{7}{4} + \frac{\sqrt{17\sqrt{17} - 47}}{8} \approx 2.350687.
    \end{align*}
    Indeed, since $r=2$, the upcoming Theorem~\ref{thm:schatten_approx_psmall} shows that these are the only sorted solutions of that system of equations and that an optimal approximant occurs among them.
\end{example}

For $1 < p < 2$, the next theorem bounds the number of sorted solutions of~\eqref{eq:schatten_p_nonlinear_equation} and shows that only the solutions with the smallest and largest multipliers need to be compared.

\begin{theorem}\label{thm:schatten_approx_psmall}
    Suppose $r \leq n$ are positive integers, $p \in (1,2)$, and $\bv \in \IRn^n$ has $\|\bv\|_2 = 1$ and $v_1 \geq v_2 \geq \cdots \geq v_n$. Then there exist at most $r$ pairs $(\mu,\bw)$, where $\mu \geq 0$ and $\bw = (w_1,\ldots,w_r,0,\ldots,0)$ with $w_1 \geq w_2 \geq \cdots \geq w_r \geq 0$, such that
    \begin{align}\label{eq:schatten_p_nonlinear_equation_psmall}
        \|\bw\|_2 = 1 \quad \text{and} \quad w_j - v_j = \big(\mu w_j\big)^{1/(p-1)} \ \ \text{for all} \ \ j \in \{1,2,\ldots,r\}.
    \end{align}
    Furthermore, there is a unique such pair $(\mu_-,\bw_-)$ with the smallest value of $\mu$ and a unique such pair $(\mu_+,\bw_+)$ with the largest value of $\mu$. For the $\ell_p$-norm,
    \[
        \normdist{r}{\bv} = \min\left\{\|\bv-\bw_-\|_p,\ \|\bv-\bw_+\|_p\right\}.
    \]
\end{theorem}

The proof of this theorem is quite long, so we leave it to the appendix.

\section{The vector Ky Fan norms}\label{sec:ky_fan}

We now solve Problem~\ref{prob:sing_values_minimize} for the vector Ky Fan $k$-norm $\|\cdot\|_{(k)}$.

\begin{theorem}\label{thm:ky_fan_main}
    Suppose $k,r \leq n$ are positive integers, and $\bv \in \IRn^n$ has $v_1 \geq v_2 \geq \cdots \geq v_n$ and $\|\bv\|_2 = 1$. Let $\gamma \geq 0$ be the unique solution of the equation $\sum_{j=1}^r (v_j+\gamma)^2 = 1$ (as in Theorem~\ref{thm:op_norm}), and define
    \[
    	\Delta := \big\{0,\gamma\big\} \cup \left\{ v_\ell : \ell \in \big\{\max\{r,k\}+1, \ldots, \min\{r+k-1,n\}\big\} \ \text{and} \ v_\ell \leq \gamma \right\}.
    \]
    For each $\delta \in \Delta$, define
    \begin{align}\label{eq:w_gamma_delta}
    	\bw_{\delta} := \left(\sqrt{1-\sum_{j=2}^r(v_j+\delta)^2}, v_2+\delta, \ldots, v_r+\delta, 0, \ldots, 0\right).
    \end{align}
    Then, for the vector Ky Fan $k$-norm, we have
    \[
    	\normdist{r}{\bv} = \min_{\delta\in\Delta}\big\{\|\bv-\bw_{\delta}\|_{(k)}\big\}.
    \]
\end{theorem}

In particular, Theorem~\ref{thm:ky_fan_main} says that Problem~\ref{prob:sing_values_minimize} for the vector Ky Fan $k$-norm can be reduced to a finite computation: it can be solved by checking the at most $\min\{r-1, k-1, n-r, n-k\} + 2$ candidate vectors $\{\bw_{\delta} : \delta \in \Delta\}$. When $k = n$, the candidate $\bw_0$ is optimal, recovering the $\ell_1$-norm formula in Theorem~\ref{thm:trace_norm}. When $k = 1$, the candidate $\bw_\gamma$ is optimal, recovering the $\ell_\infty$-norm formula in Theorem~\ref{thm:op_norm}.

\begin{proof}[Proof of Theorem~\ref{thm:ky_fan_main}]
    If $r = 1$ then every vector $\bw_\delta$ is equal to $(1,0,\ldots,0)$, which is optimal by Proposition~\ref{prop:r1_case_svd}. If $\gamma = 0$ then $\bw_0 = \bv$, so the result is again immediate. We thus assume for the remainder of the proof that $r \geq 2$ and $\gamma > 0$.

    For $x \in \IR$, define $x_+ := \max\{x,0\}$. For every nonnegative vector $\bz \in \IRn^n$, we have
    \begin{align}\label{eq:ky_fan_threshold}
        \|\bz\|_{(k)} = \min_{t \geq 0}\left\{kt + \sum_{j=1}^n(z_j-t)_+\right\}.
    \end{align}
    Indeed, the expression being minimized is an upper bound on the sum of the $k$ largest entries of $\bz$, and equality holds when $t$ equals the $k$-th largest entry of $\bz$.

    By Theorem~\ref{thm:sing_val_restrictions}, it suffices to minimize $\|(d_1,d_2,\ldots,d_r,v_{r+1},\ldots,v_n)\|_{(k)}$ over all $d_1,d_2,\ldots,d_r \geq 0$ satisfying $\sum_{j=1}^r(v_j+d_j)^2 = 1$. We first minimize the expression in Equation~\eqref{eq:ky_fan_threshold}, for each fixed $t$, over all such $d_1, d_2, \ldots, d_r$. For $t \in [0,\gamma]$, define
    \[
        \alpha(t) := \sqrt{1-\sum_{j=2}^r(v_j+t)^2} - v_1,
    \]
    and let $\bw_t \in \cS_r$ denote the vector given by Equation~\eqref{eq:w_gamma_delta}, even when $t \notin \Delta$. Since $\sum_{j=1}^r(v_j+t)^2 \leq 1$, we have $\alpha(t) \geq t$.

    Given any admissible $d_1, d_2, \ldots, d_r$, define $c_j := (d_j-t)_+$ and $c := \sum_{j=1}^r c_j$. Since $d_j \leq t + c_j$, $v_j \leq v_1$, and $\sum_{j=1}^r c_j^2 \leq c^2$, we have
    \begin{align*}
        1 = \sum_{j=1}^r(v_j+d_j)^2
        & \leq \sum_{j=1}^r(v_j+t+c_j)^2 \\
        & \leq \sum_{j=1}^r(v_j+t)^2 + 2(v_1+t)c + c^2 \\
        & = (v_1+t+c)^2 + \sum_{j=2}^r(v_j+t)^2.
    \end{align*}
    It follows that $c \geq \alpha(t)-t$, with equality when $(d_1, d_2, \ldots, d_r) =
    (\alpha(t), t, \ldots, t)$, corresponding to the approximant $\bw_t$. Thus the minimum of the threshold objective at this fixed value of $t$ is
    \[
        \Psi(t) := \alpha(t) + (k-1)t + \sum_{j=r+1}^n(v_j-t)_+.
    \]
    
    If $t \geq \gamma$ then the minimum value of $\sum_{j=1}^r(d_j-t)_+$ is zero, attained by $d_1 = d_2 = \cdots = d_r = \gamma$, so for any such $t$ we thus have
    \[
        \|\bv-\bw_\gamma\|_{(k)} \leq kt + \sum_{j=r+1}^n(v_j-t)_+.
    \]
    Minimizing over $t \geq 0$ therefore gives
    \begin{align}\label{eq:ky_fan_reduction}
        \normdist{r}{\bv} = \min\left\{\|\bv-\bw_\gamma\|_{(k)}, \min_{t \in [0,\gamma]}\big\{\Psi(t)\big\}\right\}.
    \end{align}
    Furthermore, $\|\bv-\bw_t\|_{(k)} \leq \Psi(t)$ for every $t \in [0,\gamma]$, so if the second term attains the minimum in Equation~\eqref{eq:ky_fan_reduction}, then a minimizing $t$ gives an optimal approximant $\bw_t$.

    The function $t \mapsto 1-\sum_{j=2}^r(v_j+t)^2$ is nonnegative and concave on $[0,\gamma]$. Since the square-root function is increasing and concave, $\alpha(t)$ is concave on $[0,\gamma]$ as well. Since $\Psi(t) - \alpha(t)$ is piecewise affine, with breakpoints at whichever values of $v_{r+1}$, $\ldots$, $v_n$ belong to $(0,\gamma)$, we conclude that $\Psi(t)$ is piecewise concave, so its minimum is attained at $0$, $\gamma$, or one of these breakpoints.

    It remains to show that any such minimizing value belongs to $\Delta$ (i.e., that if the minimum is attained at some $v_\ell \in (0,\gamma)$ then $\ell$ can be chosen so that $k + 1 \leq \ell \leq r+k-1$). For $0 < t < \gamma$, we have
    \begin{align}\label{ineq:ky_fan_alpha_derivative}
        -(r-1) < \alpha^\prime(t) = -\frac{\sum_{j=2}^r(v_j+t)}{\sqrt{1-\sum_{j=2}^r(v_j+t)^2}} < 0.
    \end{align}
    Indeed, the denominator is strictly larger than $v_1+t$, which is at least every $v_j+t$ in the numerator.

    Suppose that $v_\ell \in (0,\gamma)$ is such that $\Psi(t)$ attains its minimum at $t = v_\ell$, and define
    \[
        p := \big|\{j \in \{r+1,\ldots,n\} : v_j > v_\ell\}\big| \qquad \text{and} \qquad q := \big|\{j \in \{r+1,\ldots,n\} : v_j \geq v_\ell\}\big|.
    \]
    Since $\Psi(t)$ is minimized at the interior point $t = v_\ell$, its left and right derivatives there satisfy
    \[
        \alpha^\prime(v_\ell) + k-1-q \leq 0 \qquad \text{and} \qquad \alpha^\prime(v_\ell) + k-1-p \geq 0.
    \]
    Since $p$ and $q$ are integers, Inequality~\eqref{ineq:ky_fan_alpha_derivative} then implies
    \[
        p \leq k-2 \qquad \text{and} \qquad q \geq k-r+1.
    \]
    In particular, $r+p+1 \leq r+k-1$ and $r+q \geq k+1$. Since $v_j = v_\ell$ for all $j \in \{r+p+1,\ldots,r+q\}$, there exists an index $j$ for which $v_j = v_\ell$ and
    \[
        k + 1 \leq j \leq r+k-1,
    \]
    which completes the proof.
\end{proof}

The following example shows that either the endpoints $0$ and $\gamma$ or the interior candidates $v_\ell$ can be optimal in Theorem~\ref{thm:ky_fan_main}.

\begin{example}\label{exam:ky_fan_breakpoint}
    Let $n = 11$, $r = 6$, and $k = 7$, and measure distance using the vector Ky Fan $7$-norm. For a non-increasing unit vector $\bv = (v_1,\ldots,v_{11}) \in \IRn^{11}$, let
    \[
        \Delta(\bv) := \left\{ \delta \in\{\gamma(\bv), v_8, v_{9}, v_{10}, v_{11}, 0\} : \sum_{j=1}^6(v_j+\delta)^2\leq 1 \right\},
    \]
    where $\gamma(\bv) \geq 0$ is the unique solution of the equation $\sum_{j=1}^6 (v_j+\gamma(\bv))^2 = 1$. For each $\delta \in \Delta(\bv)$, define
    \[
        \bw_{\delta}(\bv) := \left(\sqrt{1-\sum_{j=2}^6(v_j+\delta)^2}, v_2+\delta, \ldots, v_6+\delta, 0, 0, 0, 0, 0 \right).
    \]
    
    Now consider the following five vectors:
    \begin{align*}
        \bv_1 & := \frac{1}{555}(228, 228, 228, 228, 223, 204, 93, 9, 3, 2, 1), \\
        \bv_2 & := \frac{1}{555}(286, 285, 269, 215,  95,  93, 93, 9, 3, 2, 1), \\
        \bv_3 & := \frac{1}{555}(361, 233, 175, 171, 169, 162, 93, 9, 3, 2, 1), \\
        \bv_4 & := \frac{1}{555}(452, 166, 133, 132, 132, 122, 93, 9, 3, 2, 1), \\
        \bv_5 & := \frac{1}{555}(506, 93,  93,  93,  93,  93,  93, 9, 3, 2, 1).
    \end{align*}
    Then $\|\bv_j\|_2 = 1$ for each $j \in \{1,2,3,4,5\}$. Furthermore, the five $\gamma$ values
    \begin{align*}
        \gamma(\bv_1) & = \frac{\sqrt{1845385} - 1339}{3330}, & \gamma(\bv_2) & = \frac{\sqrt{1597513} - 1243}{3330}, & \gamma(\bv_3) & = \frac{\sqrt{1667905} - 1271}{3330}, \\
        \gamma(\bv_4) & = \frac{\sqrt{1345233} - 1137}{3330}, & \gamma(\bv_5) & = \frac{\sqrt{995305} - 971}{3330},
    \end{align*}
    satisfy $v_8 = 9/555 > \gamma(\bv_j) > 3/555 = v_9$ for each $j \in \{1,2,3,4,5\}$, so
    \[
        \Delta(\bv_j) = \left\{\gamma(\bv_j), \ \frac{3}{555}, \ \frac{2}{555}, \ \frac{1}{555}, \ 0\right\},
    \]
    for each $j \in \{1,2,3,4,5\}$.
    
    Direct computation then shows that
    \begin{align*}
        \normdist{6}{\bv_1} & = \frac{5\sqrt{1845385} - 6083}{3330} \approx 0.2130 \quad (\text{attained by} \ \delta = \gamma(\bv_1)), \\
        \normdist{6}{\bv_2} & = \frac{3\sqrt{9417} - 172}{555} \approx 0.2146 \quad (\text{attained by} \ \delta = 3/555), \\
        \normdist{6}{\bv_3} & = \frac{3\sqrt{15045} - 250}{555} \approx 0.2126 \quad (\text{attained by} \ \delta = 2/555), \\
        \normdist{6}{\bv_4} & = \frac{\sqrt{211673} - 343}{555} \approx 0.2110 \quad (\text{attained by} \ \delta = 1/555), \\
        \normdist{6}{\bv_5} & = \frac{6\sqrt{7355} - 398}{555} \approx 0.2100 \quad (\text{attained by} \ \delta = 0),
    \end{align*}
    and that the value of $\delta$ attaining each minimum is unique. In particular, each of the five members of $\Delta(\bv_j)$ is optimal for a different choice of $\bv_j$.
\end{example}

\section{Vectors farthest from \texorpdfstring{$\boldsymbol{\cS_r}$}{Sr}}\label{sec:farthest_from_lowrank}

For a given symmetric gauge function, we now maximize $\normdist{r}{\bv}$ over vectors $\bv \in \IRn^n$ with $\|\bv\|_2 = 1$. These are the vectors that are hardest to approximate by an element of $\cS_r$, and we will see that they are very norm-dependent. We start with a general result that applies to arbitrary symmetric gauge functions:

\begin{theorem}\label{thm:symmetric_gauge_flat_prefix}
    Suppose $r \leq n$ are positive integers and $f : \IR^n \rightarrow \IR$ is a symmetric gauge function. Then $\normdist{r}{\bv}$ is maximized over vectors $\bv \in \IRn^n$ with $\|\bv\|_2 = 1$ by a sorted vector satisfying $v_1 = v_2 = \cdots = v_r$. Furthermore, if $r < n$ then every sorted maximizing vector satisfies $v_1 = v_2 = \cdots = v_{r+1}$.
\end{theorem}

\begin{proof}
    The $r = n$ case is trivial, so suppose that $r < n$. Let $\bv = (\ba,\bb)$ be a sorted maximizer, where $\ba=(v_1, \ldots, v_r)$ and $\bb = (v_{r+1}, \ldots, v_n)$. Define
    \[
        \alpha := v_{r+1}, \qquad \beta := \sqrt{r\alpha^2+\|\bb\|_2^2}, \qquad \text{and} \qquad \widetilde{\bv} := \frac{1}{\beta}(\alpha\one_r,\bb).
    \]
    Since $a_j \geq \alpha$ for every $1\leq j \leq r$, we have $0<\beta\leq1$, with equality in the upper bound if and only if $v_1 = v_2 = \cdots = v_{r+1}$. Furthermore, $\widetilde{\bv}$ is a sorted unit vector.

    By Theorem~\ref{thm:sing_val_restrictions}, there exists $\bd \in \IRn^r$ such that
    \[
        \widetilde{\bw} := \left(\frac{\alpha}{\beta}\one_r+\bd,\mathbf{0}\right)
    \]
    is a closest approximant of $\widetilde{\bv}$. Since $\|\widetilde{\bw}\|_2 = 1$, we have
    \[
        2\alpha\beta\sum_{j=1}^r d_j+\beta^2\|\bd\|_2^2=\|\bb\|_2^2.
    \]
    It follows that
    \begin{align*}
        \|\ba+\beta\bd\|_2^2 & = \|\ba\|_2^2+2\beta(\ba\cdot\bd)+\beta^2\|\bd\|_2^2 \\
        & \geq\|\ba\|_2^2+2\alpha\beta\sum_{j=1}^r d_j+\beta^2\|\bd\|_2^2 = \|\ba\|_2^2+\|\bb\|_2^2=1.
    \end{align*}
    By continuity, we can choose $s\in[0,1]$ so that $\bw := (\ba+s\beta\bd, \mathbf{0}) \in \cS_r$. Thus
    \begin{align*}
        \normdist{r}{\bv} \leq f(\bv-\bw)=f(s\beta\bd,\bb)\leq f(\beta\bd,\bb) =\beta f\left(\bd,\frac{\bb}{\beta}\right) = \beta\normdist{r}{\widetilde{\bv}} \leq \beta\normdist{r}{\bv}.
    \end{align*}
    Since $\normdist{r}{\bv}>0$, we conclude that $\beta=1$, as desired.
\end{proof}

The next example shows that, even when $r = 1$, the conclusion of Theorem~\ref{thm:symmetric_gauge_flat_prefix} cannot be extended to the largest $r+2$ entries.

\begin{example}\label{exam:non_flat_extreme}
    Let $n = 3$ and $r = 1$, and let $f : \IR^3 \rightarrow \IR$ be the symmetric gauge function defined by
    \[
        f(\bx) = \|\bx\|_1 + 3\|\bx\|_\infty.
    \]
    Equivalently, if $|\bx|_1^\downarrow\geq|\bx|_2^\downarrow\geq|\bx|_3^\downarrow$ are the sorted absolute values of the coordinates, then $f(\bx)=4|\bx|_1^\downarrow+|\bx|_2^\downarrow+|\bx|_3^\downarrow$.
    
    For a given $\bv \in \IRn^3$ with $\|\bv\|_2 = 1$, the only feasible approximating vectors $\bw \in \cS_1$ have one entry equal to $1$ and the others equal to $0$. By Theorem~\ref{thm:sing_val_restrictions}, the entry equal to $1$ can be chosen to be in the same position as the largest entry of $\bv$, so we will assume without loss of generality that $v_1 \geq v_2 \geq v_3$ and $\bw = (1,0,0)$. It follows that
    \begin{align}\label{eq:weird_norm_max}
        \normdist{1}{\bv} = 4v_2 + (1 - v_1) + v_3,
    \end{align}
    where we used the fact that $(v_1+v_2)^2 \geq v_1^2 + v_2^2 + v_3^2 = 1$, so $v_2 \geq 1-v_1$.

    By Theorem~\ref{thm:symmetric_gauge_flat_prefix}, every sorted maximizer has $v_1 = v_2$. Applying the Cauchy--Schwarz inequality to Equation~\eqref{eq:weird_norm_max} thus gives
    \[
        \normdist{1}{\bv} = 1 + \frac{1}{2}(3v_1 + 3v_2 + 2v_3) \leq 1 + \frac{\sqrt{22}}{2} = 1 + \sqrt{\frac{11}{2}}.
    \]
    Equality holds if and only if $\bv = (3,3,2)/\sqrt{22}$, so this is the unique sorted maximizer, which gives
    \[
        \normdist{1}{\bv} = 1 + \sqrt{\frac{11}{2}} \approx 3.34521.
    \]
\end{example}

\subsection{The \texorpdfstring{$\boldsymbol{\ell_p}$}{p}-norms when \texorpdfstring{$\boldsymbol{p \leq 2}$}{p <= 2}}\label{sec:farthest_from_lowrank_schatten}

For the $\ell_p$-norms, we can say a bit more about the maximizers, so we now specialize to these norms. We start with the $\ell_p$-norms for $1 \leq p \leq 2$:

\begin{theorem}\label{thm:schatten_farthest_psmall}
    Suppose $r \leq n$ are positive integers and $p \in [1,2]$. For the $\ell_p$-norm, $\normdist{r}{\bv}$ is maximized (over vectors $\bv \in \IRn^n$ with $\|\bv\|_2 = 1$) by $\bv = \one_n/\sqrt{n}$. Furthermore, if $r < n$ then this maximizer is unique.
\end{theorem}

\begin{proof}
    The $r = n$ case is immediate, so suppose $r < n$ and let $\bu := \one_n/\sqrt{n}$. Choose a sorted global maximizer $\bv$ of $\mathcal{D}_r$, which exists by compactness and continuity. Theorem~\ref{thm:symmetric_gauge_flat_prefix} tells us that $a := v_1 = v_2 = \cdots = v_r$. Every entry of $\bv$ is at most $a$, so $1 = \|\bv\|_2^2 \leq na^2$ and thus $a \geq 1/\sqrt{n}$.

    By Theorem~\ref{thm:sing_val_restrictions}, we can choose a closest approximant $\bz \in \cS_r$ to $\bu$ and numbers $d_1, d_2, \ldots, d_r \geq 0$ satisfying
    \begin{align*}
        \bz = \left(\frac{1}{\sqrt{n}} + d_1, \frac{1}{\sqrt{n}} + d_2, \ldots, \frac{1}{\sqrt{n}} + d_r, 0, \ldots, 0\right).
    \end{align*}
    Since $ra^2 \leq \|\bv\|_2^2 = 1$ and
    \[
        \sum_{j=1}^r(a+d_j)^2 \geq \sum_{j=1}^r\left(\frac{1}{\sqrt{n}} + d_j\right)^2 = \|\bz\|_2^2 = 1,
    \]
    continuity gives $t \in [0,1]$ such that $\bw := (a+td_1, a+td_2, \ldots, a+td_r, 0, \ldots, 0) \in \cS_r$. Since $1 \leq p \leq 2$, standard inequalities between $\ell_p$- and $\ell_2$-norms on $\IR^{n-r}$ give
    \begin{align*}
        \normdist{r}{\bv}^p & \leq \|\bv-\bw\|_p^p \\
        & = t^p\left(\sum_{j=1}^r d_j^p\right) + \left(\sum_{j=r+1}^n v_j^p\right) \\
        & \leq \left(\sum_{j=1}^r d_j^p\right) + (n-r)^{1-p/2}\big(1-ra^2\big)^{p/2} \\
        & \leq \left(\sum_{j=1}^r d_j^p\right) + \frac{n-r}{n^{p/2}} = \normdist{r}{\bu}^p.
    \end{align*}
    Because $\bv$ is a global maximizer, equality holds throughout. The final inequality is strict if $a > 1/\sqrt{n}$, so $a = 1/\sqrt{n}$. Since every entry of $\bv$ is at most $1/\sqrt{n}$ and $\|\bv\|_2 = 1$, we conclude that $\bv = \bu$, so $\bu = \one_n/\sqrt{n}$ is the unique maximizer.
\end{proof}

Although the flat vector $\bv = \one_n/\sqrt{n}$ is farthest from $\cS_r$ for $1 \leq p \leq2$, we recall that a closest approximant of $\one_n/\sqrt{n}$ need not be flat. Example~\ref{exam:p_32_nonunique} demonstrates this for $p = 3/2$, $n = 16$, and $r = 2$: one closest approximant is
\[
    \bw = \left(\frac{2 + \sqrt{5 - \sqrt{17}}}{\sqrt{17} - 1}, \frac{2 - \sqrt{5 - \sqrt{17}}}{\sqrt{17} - 1}, 0, 0, \ldots, 0\right).
\]

\subsection{The \texorpdfstring{$\boldsymbol{\ell_\infty}$}{infinity}-norm}\label{sec:farthest_from_lowrank_maxp}

For the $\ell_\infty$-norm, a maximizing vector might still be $\bv=\one_n/\sqrt{n}$, but there is one other possibility:

\begin{theorem}\label{thm:schatten_farthest_pinfty}
    Suppose $r < n$ are positive integers. For the $\ell_\infty$-norm,
    \[
        \max_{\bv\in\IRn^n} \big\{ \normdist{r}{\bv} : \|\bv\|_2 = 1 \big\} = \max\left\{\frac{1}{\sqrt{r+1}}, \frac{1}{\sqrt{r}}-\frac{1}{\sqrt{n}}\right\}.
    \]
    Furthermore, the unique sorted maximizing vector is:
    \begin{itemize}
        \item $\bv = \one_n/\sqrt{n}$ if $1/\sqrt{n} \leq 1/\sqrt{r}-1/\sqrt{r+1}$;
        \item $\bv = (\underbrace{1,\ldots,1}_{r+1},0,\ldots,0)/\sqrt{r+1}$ otherwise.
    \end{itemize}
\end{theorem}

\begin{proof}
    By Theorem~\ref{thm:symmetric_gauge_flat_prefix}, every sorted maximizer $\bv$ of $\cD_r$ satisfies $v_1 = v_2 = \cdots = v_r$. For any sorted unit vector $\bv \in \IRn^n$ with this property, Theorem~\ref{thm:op_norm} gives $r(v_1+\gamma)^2 = 1$, so
    \begin{align}\label{eq:op_norm_max_vr1_gamma}
        \normdist{r}{\bv} = \max\left\{v_{r+1}, \frac{1}{\sqrt{r}} - v_1\right\}.
    \end{align}
    We can now maximize the two quantities on the right-hand side of Equation~\eqref{eq:op_norm_max_vr1_gamma} separately. Since $\bv$ is sorted, we have
    \[
        (r+1)v_{r+1}^2 \leq \sum_{j=1}^n v_j^2 = 1 \leq n v_1^2.
    \]
    Equality holds on the left if and only if $\bv$ is the sorted $(r+1)$-flat vector, and on the right if and only if $\bv = \one_n/\sqrt{n}$. Thus the two quantities have maxima $1/\sqrt{r+1}$ and $1/\sqrt{r} - 1/\sqrt{n}$, respectively, which gives the claimed maximum of $\cD_r$.

    To see that the sorted maximizer is unique, it suffices to show that these two maxima are different. Indeed, if they were equal then we would have
    \[
        \frac{1}{n} = \left(\frac{1}{\sqrt{r}} - \frac{1}{\sqrt{r+1}}\right)^2 = \frac{1}{r} + \frac{1}{r+1} - \frac{2}{\sqrt{r(r+1)}},
    \]
    which is impossible since $r^2 < r(r+1) < (r+1)^2$ implies that the right-hand side is irrational.
\end{proof}

\subsection{The \texorpdfstring{$\boldsymbol{\ell_p}$}{p}-norm when \texorpdfstring{$\boldsymbol{p > 2}$}{p > 2}}\label{sec:farthest_from_lowrank_largep}

For $2 < p < \infty$, every maximizing vector still has equal nonzero entries, but (unlike in the $1 \leq p \leq 2$ and $p = \infty$ cases) its support size can lie strictly between $r+1$ and $n$:

\begin{theorem}\label{thm:schatten_farthest_plarge}
    Suppose $r < n$ are positive integers and $p \in (2,\infty)$. For the $\ell_p$-norm, every sorted maximizer of $\normdist{r}{\bv}$ over vectors $\bv \in \IRn^n$ with $\|\bv\|_2=1$ has the form
    \[
        \bv = \frac{1}{\sqrt{s}}(\underbrace{1,1,\ldots,1}_{s},0,0,\ldots,0)
    \]
    for some $s\in\{r+1,\ldots,n\}$. Consequently,
    \[
        \max_{\bv\in\IRn^n}\big\{\normdist{r}{\bv} : \|\bv\|_2=1 \big\} = \max_{s\in\{r+1,\ldots,n\}}\left\{\left(r\left(\frac{1}{\sqrt r}-\frac{1}{\sqrt s}\right)^p + \frac{s-r}{s^{p/2}} \right)^{1/p}\right\}.
    \]
\end{theorem}

\begin{proof}
    Let $\bv$ be a sorted unit vector and set $x_j := v_j^2$ for $1 \leq j \leq n$. By Theorem~\ref{thm:symmetric_gauge_flat_prefix}, it suffices to consider
    \[
        \Delta_r:=\left\{\bx\in\IRn^n:x_1=\cdots=x_r\geq x_{r+1}\geq\cdots\geq x_n,\ \sum_{j=1}^n x_j=1\right\}.
    \]
    For every $\bx\in\Delta_r$, the first $r$ entries of $\bv$ are equal. Permuting the first $r$ entries of a closest approximant supported on these coordinates thus leaves the distance unchanged. By the uniqueness assertion in Theorem~\ref{thm:schatten_approx}, these entries of the approximant must all be equal to $1/\sqrt{r}$. Consequently,
    \[
        \normdist{r}{\bv}^p = r\left(\frac{1}{\sqrt{r}} - \sqrt{x_1}\right)^p + \sum_{j=r+1}^n x_j^{p/2}.
    \]

    The first term on the right-hand side is convex in $x_1$, since $1/\sqrt{r} - \sqrt{x_1}$ is nonnegative and convex on $[0,1/r]$ and $t\mapsto t^p$ is increasing and convex on $[0,\infty)$. The sum is strictly convex in $(x_{r+1},\ldots,x_n)$ since $p>2$. These last $n-r$ entries uniquely determine $\bx \in \Delta_r$, so the entire expression is strictly convex on $\Delta_r$.

    For $r \leq s\leq n$, let $\by_s := (\one_s,\mathbf{0})/s\in\IR^n$. We can write every $\bx\in\Delta_r$ as the convex combination
    \[
        \bx = \sum_{s=r}^n s(x_s-x_{s+1})\by_s, \qquad \sum_{s=r}^n s(x_s-x_{s+1})=1.
    \]
    Strict convexity implies that every maximizer equals $\by_s$ for some $s$. The choice $s = r$ gives distance zero, so $s\geq r+1$. Taking square roots of the entries and substituting into the distance formula above finishes the proof.
\end{proof}

We now present an example to show that intermediate values of $s$ can indeed be optimal in Theorem~\ref{thm:schatten_farthest_plarge}.

\begin{example}\label{exam:schatten_farthest_inter_m}
    Let $r = 2$, $n = 5$, and $p = 9/2$, and measure distance using the $\ell_p$-norm. By Theorem~\ref{thm:schatten_farthest_plarge}, every sorted maximizing vector must be one of
    \[
        \bv_1 = \frac{1}{\sqrt{3}}(1, 1, 1, 0, 0), \quad \bv_2 = \frac{1}{2}(1, 1, 1, 1, 0), \quad \text{or} \quad \bv_3 = \frac{1}{\sqrt{5}}(1, 1, 1, 1, 1).
    \]
    Theorem~\ref{thm:schatten_approx} shows that a closest approximant to each of these vectors is $\bw = (1, 1, 0, 0, 0)/\sqrt{2}$. Computing the $\ell_p$-norm distance then gives
    \begin{align*}
        \normdist{2}{\bv_1} & = \|\bv_1 - \bw\|_p = \left(2\left(\frac{1}{\sqrt{2}} - \frac{1}{\sqrt{3}}\right)^{9/2} + \left(\frac{1}{\sqrt{3}}\right)^{9/2}\right)^{2/9} \approx 0.5777, \\
        \normdist{2}{\bv_2} & = \|\bv_2 - \bw\|_p = \left(2\left(\frac{1}{\sqrt{2}} - \frac{1}{2}\right)^{9/2} + 2\left(\frac{1}{2}\right)^{9/2}\right)^{2/9} \approx 0.5857, \quad \text{and} \\
        \normdist{2}{\bv_3} & = \|\bv_3 - \bw\|_p = \left(2\left(\frac{1}{\sqrt{2}} - \frac{1}{\sqrt{5}}\right)^{9/2} + 3\left(\frac{1}{\sqrt{5}}\right)^{9/2}\right)^{2/9} \approx 0.5781.
    \end{align*}
    It follows that $\bv_2$ (corresponding to $s = 4$ in Theorem~\ref{thm:schatten_farthest_plarge}) is the unique sorted maximizer of $\normdist{2}{\cdot}$ for this norm. In particular, $\normdist{2}{\cdot}$ is not maximized by either $s = r+1$ or $s = n$.
\end{example}

We close this subsection by noting that Theorem~\ref{thm:schatten_farthest_plarge} does not extend to general symmetric gauge functions. Indeed, Example~\ref{exam:non_flat_extreme} shows that there exist symmetric gauge functions for which the quantity $\normdist{r}{\bv}$ is not maximized by a vector of the form
\[
    \bv = \frac{1}{\sqrt{s}}(\underbrace{1,1,\ldots,1}_{s},0,0,\ldots,0)
\]
for any value of $s$.

\subsection{The vector Ky Fan norms}\label{sec:farthest_from_ky_fan}

We now consider the vector Ky Fan $k$-norms. When $k > r+1$, we can strengthen Theorem~\ref{thm:symmetric_gauge_flat_prefix} further by showing that the largest $k$ (not just the largest $r+1$) entries of a sorted maximizer must all be equal:

\begin{theorem}\label{thm:ky_fan_flat_prefix}
    Suppose $1 \leq r, k < n$ are integers. For the vector Ky Fan $k$-norm, every sorted maximizer of $\normdist{r}{\bv}$ over vectors $\bv \in \IRn^n$ with $\|\bv\|_2 = 1$ satisfies $v_1 = v_2 = \cdots = v_k$.
\end{theorem}

\begin{proof}
    The case $k\leq r+1$ follows from Theorem~\ref{thm:symmetric_gauge_flat_prefix}, so suppose that $k>r+1$ and let $\ell:=k-r$. By that same theorem, every sorted maximizer has the form $\bv=(t\one_r,\bc)$ with $t=c_1\geq\cdots\geq c_{n-r}\geq0$.

    For any $\bd \in \IRn^r$, we can include the first $\ell$ entries of $\bc$ among the $k$ largest entries of $(\bd,\bc)$, so
    \begin{align}\label{eq:vec_ky_fan_farthest_min_b}
        \|(\bd,\bc)\|_{(k)} = \sum_{j=1}^{\ell}c_j+\|(\bd,c_{\ell+1},\ldots,c_{n-r})\|_{(r)}.
    \end{align}
    By Theorem~\ref{thm:sing_val_restrictions}, it follows that
    \begin{align}\label{eq:vec_ky_fan_farthest_min}
        \normdist{r}{\bv} = \sum_{j=1}^{\ell}c_j + \min_{\bd \in \IRn^r}\big\{\|(\bd,c_{\ell+1},\ldots,c_{n-r})\|_{(r)} : \|t\one_r+\bd\|_2 = 1\big\}.
    \end{align}
    This formula holds for every sorted unit vector of the form $(t\one_r,\bc)$, even if $c_1 < t$.

    Let $m:=\sqrt{\sum_{j=1}^{\ell}c_j^2/\ell}$. Replacing $c_1,\ldots,c_\ell$ by $m$ preserves normalization and ordering, since $c_1\geq m\geq c_\ell$. It also leaves the minimum in Equation~\eqref{eq:vec_ky_fan_farthest_min} unchanged. By the Cauchy--Schwarz inequality, $\sum_{j=1}^{\ell}c_j\leq\ell m$, with equality if and only if $c_1=\cdots=c_\ell$. Maximality thus forces $c_1=\cdots=c_\ell$, and since $c_1=t$ for our original maximizer, the result follows.
\end{proof}

It follows that a maximizing vector for the vector Ky Fan $k$-norm has at most $n - \max\{k,r+1\} + 1$ distinct entries. However, the number of distinct entries cannot be bounded independently of $r$, $k$, and $n$:

\begin{theorem}\label{thm:ky_fan_farthest_levels}
    For every positive integer $N$, there exist positive integers $r < k \leq n$ such that, for the vector Ky Fan $k$-norm, every maximizer of $\normdist{r}{\bv}$ over vectors $\bv \in \IRn^n$ with $\|\bv\|_2 = 1$ has at least $N$ distinct entries.
\end{theorem}

\begin{proof}
    Fix $N$ and define $h := 12N^3$. For an integer $m \geq 9h$, define $r := hm+1$, $k := m^2-hm$, and $n := m^2$. Notice that $n = k+r-1$ and $k \geq 8hm = 8(r-1) \geq 4r$.

    By Theorem~\ref{thm:ky_fan_flat_prefix}, it suffices to consider sorted unit vectors of the form
    \[
        \bv = \frac{1}{m}(s\one_k, x_1, x_2, \ldots, x_{r-1}),
    \]
    where $s \geq x_1 \geq x_2 \geq \cdots \geq x_{r-1} \geq 0$. Since
    \[
        ks^2 \leq ks^2 + \sum_{j=1}^{r-1}x_j^2 = m^2 \leq ns^2,
    \]
    we have $1 \leq s \leq m/\sqrt{k}$. Let $t := s/m$, so $\gamma = 1/\sqrt{r} - t$ in Theorem~\ref{thm:ky_fan_main}. For $q \in [0,1]$, we have
    \[
        \frac{q}{m} \leq t \leq \frac{1}{\sqrt{k}} \leq \frac{1}{2\sqrt{r}} \leq \gamma,
    \]
    so Equation~\eqref{eq:w_gamma_delta} gives an approximant $\bw_{q/m} \in \cS_r$ (we do not require $q/m \notin \Delta$ at this point).

    To compute $\|\bv-\bw_{q/m}\|_{(k)}$, notice that the absolute value of the first entry of $m(\bv-\bw_{q/m})$ is
    \[
        \sqrt{m^2-(r-1)(s+q)^2}-s \geq s,
    \]
    since $m^2 \geq 4rs^2 \geq 4s^2+(r-1)(s+q)^2$. Another $k-r$ entries have absolute value $s$, and the remaining absolute values are the entries of $(q\one_{r-1},x_1,\ldots,x_{r-1})$, all of which are at most $s$. We thus need to add the $r-1$ largest entries of this latter vector. These are obtained by replacing each $x_j < q$ by $q$, so
    \begin{align}\label{eq:ky_fan_farthest_distance}
        m\|\bv-\bw_{q/m}\|_{(k)} = \sqrt{m^2-hm(s+q)^2} + (k-r-1)s + \sum_{j=1}^{r-1}\max\{x_j,q\}.
    \end{align}

    To bound the average of the right-hand side of Equation~\eqref{eq:ky_fan_farthest_distance}, notice that for $x \geq 0$ we have
    \begin{align*}
        \int_0^1 \max\{x,q\}\,\textrm{d}q & \leq \frac{1+x^2}{2}.
    \end{align*}
    Furthermore, $\sqrt{1-z} \leq 1-z/2$ for $0 \leq z \leq 1$, so
    \begin{align}\label{eq:sqrt_ky_fan}
        \sqrt{m^2-hm(s+q)^2} \leq m-\frac{h}{2}(s+q)^2 \leq m-\frac{h}{2}(1+q)^2.
    \end{align}
    Since $\int_0^1(1+q)^2\,\textrm{d}q = 7/3$, it is natural to define
    \[
        g(q) := \sum_{j=1}^{r-1}\left(\max\{x_j,q\}-\frac{1+x_j^2}{2}\right) + \frac{h}{6}\big(7-3(1+q)^2\big)
    \]
    for $0 \leq q \leq 1$, so that
    \begin{align}\label{eq:ky_fan_farthest_average}
        \int_0^1 g(q)\,\textrm{d}q \leq 0.
    \end{align}
    Using the fact that $ks^2+\sum_{j=1}^{r-1}x_j^2 = m^2 = k+r-1$ gives
    \begin{align*}
        (k-r-1)s + \sum_{j=1}^{r-1}\left(\frac{1+x_j^2}{2}\right)
        & = (k-r-1)s + r-1 - \frac{k}{2}(s^2-1) \\
        & = k-2 - \frac{k}{2}(s-1)^2 - (r+1)(s-1).
    \end{align*}
    Let $c(m) := k-2+m-7h/6$. Applying Inequality~\eqref{eq:sqrt_ky_fan} to Equation~\eqref{eq:ky_fan_farthest_distance} gives
    \begin{align}\begin{split}\label{eq:ky_fan_farthest_upper_bound}
        m\normdist{r}{\bv}-c(m)
        & \leq m\|\bv-\bw_{q/m}\|_{(k)}-c(m) \\
        & \leq g(q) - \frac{k}{2}(s-1)^2 - (r+1)(s-1) - \frac{h}{2}\big((s+q)^2-(1+q)^2\big) \\
        & \leq g(q) - \frac{k}{2}(s-1)^2 - (r+1)(s-1) \leq g(q),
    \end{split}\end{align}
    where the final pair of inequalities follows from the fact that $s \geq 1$. Integrating both sides and using Inequality~\eqref{eq:ky_fan_farthest_average} gives $m\normdist{r}{\bv} \leq c(m)$.

    Our next goal is to construct a vector $\widehat{\bv}$ for which $m\normdist{r}{\widehat{\bv}} > c(m)-1$. To see how to choose its entries, notice that equality holds in Inequality~\eqref{eq:ky_fan_farthest_average} whenever all of the $x_j$'s belong to $[0,1]$. We would thus like to choose the $x_j$'s in this interval so that $g$ is nearly constant. If $q \in (0,1)$ is different from all of the $x_j$'s then
    \[
        g^\prime(q) = \big|\{j : x_j < q\}\big| - h(1+q).
    \]
    This suggests choosing $\widehat{x}_1, \widehat{x}_2, \ldots, \widehat{x}_{r-1}$ to be $hm-2h$ ones, the $h$ numbers $1 - i/h$ for $0 \leq i < h$, and $h$ zeros, arranged in non-increasing order. Indeed, if $j/h < q < (j+1)/h$ for some integer $0 \leq j < h$ then exactly $h+j$ of these entries are less than $q$, so $g^\prime(q) = j-hq \in (-1,0)$.

    To normalize $\widehat{\bv}$, define
    \[
        b := \sum_{i=1}^{r-1}(1-\widehat{x}_i^2) = h+\sum_{i=1}^h\left(1-\frac{i^2}{h^2}\right) = \frac{5h}{3} - \frac{1}{2} - \frac{1}{6h}.
    \]
    Then $\widehat s := \sqrt{1+b/k}$ makes $\widehat{\bv} := (\widehat{s}\one_k, \widehat{x}_1, \widehat{x}_2, \ldots, \widehat{x}_{r-1})/m$ a sorted unit vector. Since $k > r$ and $n = k+r-1$, the indices $\ell$ in the definition of $\Delta$ in Theorem~\ref{thm:ky_fan_main} run from $k+1$ to $n$ (inclusive). Each of the corresponding entries of $\widehat{\bv}$ is at most $1/m \leq \gamma$, where now $\gamma = 1/\sqrt{r} - \widehat{s}/m$. Thus a closest approximant of $\widehat{\bv}$ is one of $\bw_{j/(hm)}$ for $0 \leq j \leq h$, or $\bw_\gamma$.

    To deal with $\bw_{j/(hm)}$, let $q := j/h$. We have
    \begin{align*}
        \sum_{i=1}^{r-1}\max\{\widehat{x}_i,q\} = (hm-2h) + hq + jq + \sum_{i=j+1}^h\frac{i}{h} = hm-\frac{3h}{2}+\frac{1}{2}+j+\frac{j^2-j}{2h}.
    \end{align*}
    Furthermore, since $h$ is fixed, we have $\lim_{m\rightarrow\infty}\widehat{s} = 1$ and $\lim_{m\rightarrow\infty}(r/k) = 0$. It follows that
    \begin{align*}
        \lim_{m\rightarrow\infty} (k-r-1)(\widehat{s}-1) & = \lim_{m\rightarrow\infty}\left(\frac{k-r-1}{k}\right)\left(\frac{b}{\widehat{s}+1}\right) = \frac{b}{2}, \qquad \text{and} \\
        \lim_{m\rightarrow\infty}\left(\sqrt{m^2-hm(\widehat s+q)^2}-m\right) & = \lim_{m\rightarrow\infty}\frac{-h(\widehat{s}+q)^2}{\sqrt{1-(h/m)(\widehat{s}+q)^2}+1} = -\frac{h}{2}(1+q)^2.
    \end{align*}
    Substituting into Equation~\eqref{eq:ky_fan_farthest_distance} thus gives
    \begin{align*}
        \lim_{m \rightarrow \infty}\left(m\|\widehat{\bv}-\bw_{j/(hm)}\|_{(k)}-c(m)\right) & = -\frac{h}{2}\left(1+\frac{j}{h}\right)^2 + \frac{b}{2} - \frac{h}{3} + \frac{1}{2} + j + \frac{j^2-j}{2h} \\
        & = \frac{1}{4}-\frac{j}{2h}-\frac{1}{12h} > -1.
    \end{align*}
    Thus $m\|\widehat{\bv}-\bw_{j/(hm)}\|_{(k)} > c(m)-1$ for all integers $0 \leq j \leq h$ once $m$ is sufficiently large.

    To deal with $\bw_\gamma$, we note that the $k$ largest absolute differences are $r$ copies of $\gamma$ and $k-r$ copies of $\widehat s/m$, since $\gamma \geq \widehat s/m$. Thus
    \begin{align*}
        m\|\widehat{\bv}-\bw_\gamma\|_{(k)} - c(m) & = m\sqrt{r} + (k-2r)\widehat s-c(m) \geq m(\sqrt{r}-2h-1) + \frac{7h}{6} > 0,
    \end{align*}
    where we used $\widehat{s} \geq 1$ and $\sqrt{r} > 3h$. It follows that $m\normdist{r}{\widehat{\bv}} - c(m) > -1$ in this case as well, as desired.

    Now let $\bv$ be any sorted maximizer. By Inequality~\eqref{eq:ky_fan_farthest_upper_bound}, we have
    \[
        g(q) \geq m\normdist{r}{\bv}-c(m) \geq m\normdist{r}{\widehat{\bv}}-c(m) > -1
    \]
    for all $q \in [0,1]$. Suppose (for the sake of establishing a contradiction) that $\bv$ has fewer than $N$ distinct entries. The distinct values of $x_j$ in $(0,1)$ then divide $[0,1]$ into at most $N$ subintervals, so one of them, say $[\alpha,\beta]$, has length at least $1/N$. Since no $x_j$ lies in the interior of this interval, each function $q \mapsto \max\{x_j,q\}$ is affine on $[\alpha,\beta]$. It follows that $g(q)+hq^2/2$ is affine on this interval as well, so for $\alpha \leq q \leq \beta$ we have
    \begin{align*}
        g(q) = \left(\frac{\beta-q}{\beta-\alpha}\right)g(\alpha) + \left(\frac{q-\alpha}{\beta-\alpha}\right)g(\beta) + \frac{h}{2}(q-\alpha)(\beta-q) > -1 + \frac{h}{2}(q-\alpha)(\beta-q).
    \end{align*}
    Integrating and using $g(q) > -1$ again gives
    \begin{align*}
        \int_0^1 g(q)\,\textrm{d}q > -1 + \frac{h}{2}\int_\alpha^\beta(q-\alpha)(\beta-q)\,\textrm{d}q = -1 + \frac{h(\beta-\alpha)^3}{12} \geq -1+\frac{h}{12N^3} = 0,
    \end{align*}
    contradicting Inequality~\eqref{eq:ky_fan_farthest_average} and proving the theorem.
\end{proof}

\section*{Acknowledgements}

Many of the technical arguments and examples (e.g., the proof of Theorem~\ref{thm:schatten_approx_psmall} and the numerics of Example~\ref{exam:ky_fan_breakpoint}) were found with assistance from ChatGPT and Gemini. The authors have checked, simplified, and clarified all AI-generated proofs and computations, and take full responsibility for their correctness. N.J.\ was supported by NSERC Discovery Grant number RGPIN-2022-04098.

\bibliographystyle{alpha}
\bibliography{ref}

\appendix

\section*{Appendix: Proof of Theorem~\ref{thm:schatten_approx_psmall}}

\begin{figure}[!htb]
    \centering
    \begin{tikzpicture}[x=5.0cm,y=1.55cm,>=Latex,scale=1.1]
        \foreach \dx/\dy/\heading in {
            0/2.85/{\ell=0},1.49/2.85/{1\leq\ell\leq m/2},
            0/0/{m/2<\ell<r/2},1.49/0/{2\ell\geq r}}{
            \begin{scope}[shift={(\dx,\dy)}]
                \draw[->] (0,0) -- (1.12,0) node[right] {$\mu$};
                \draw[->] (0,0) -- (0,1.90) node[above] {$F_\ell$};
                \node[font=\small] at (0.59,2.02) {$\heading$};
                \node[below left] at (0,0) {$0$};
                \draw[gray,dashed,thin] (0,1) node[left,black] {$1$} -- (1.04,1);
                \draw[gray,dashed,thin] (1,0) node[below,black] {$\mu_*$} -- (1,0.72);
                \fill[blue!65!black] (1,0.72) circle[radius=1.6pt];
            \end{scope}
        }
        \begin{scope}[shift={(0,2.85)}]
            \draw[blue!65!black,thick] (0,0.13)
                .. controls (0.55,0.13) and (0.99,0.30) .. (1,0.72);
        \end{scope}
        \begin{scope}[shift={(1.49,2.85)}]
            \draw[blue!65!black,thick,<-] (0.055,1.80)
                .. controls (0.09,0.74) and (0.35,0.42) .. (0.66,0.42)
                .. controls (0.86,0.42) and (0.99,0.51) .. (1,0.72);
        \end{scope}
        \draw[blue!65!black,thick,<-] (0.055,1.80)
            .. controls (0.09,1.07) and (0.18,0.74) .. (0.34,0.74)
            .. controls (0.51,0.74) and (0.58,1.27) .. (0.76,1.27)
            .. controls (0.90,1.27) and (0.99,1.04) .. (1,0.72);
        \begin{scope}[shift={(1.49,0)}]
            \draw[blue!65!black,thick,<-] (0.055,1.80)
                .. controls (0.10,1.09) and (0.96,1.20) .. (1,0.72);
        \end{scope}
    \end{tikzpicture}
    \caption{Schematic illustrations of the shapes of the graphs of $F_\ell$ for different values of $\ell \in \{0,1,\ldots,m\}$, illustrating Lemma~\ref{lem:app_shape} in the case $F_0(\mu_*) < 1$. If $\ell = 0$ then the graph is strictly increasing. If $1 \leq \ell \leq m/2$ then $F_\ell$ is either strictly decreasing or it decreases and then increases. If $m/2 < \ell < r/2$ then $F_\ell$ is either strictly decreasing, or it decreases and then increases and then decreases again. If $\ell \geq r/2$ then $F_\ell$ is strictly decreasing.}\label{fig:F_ell_functions}
\end{figure}
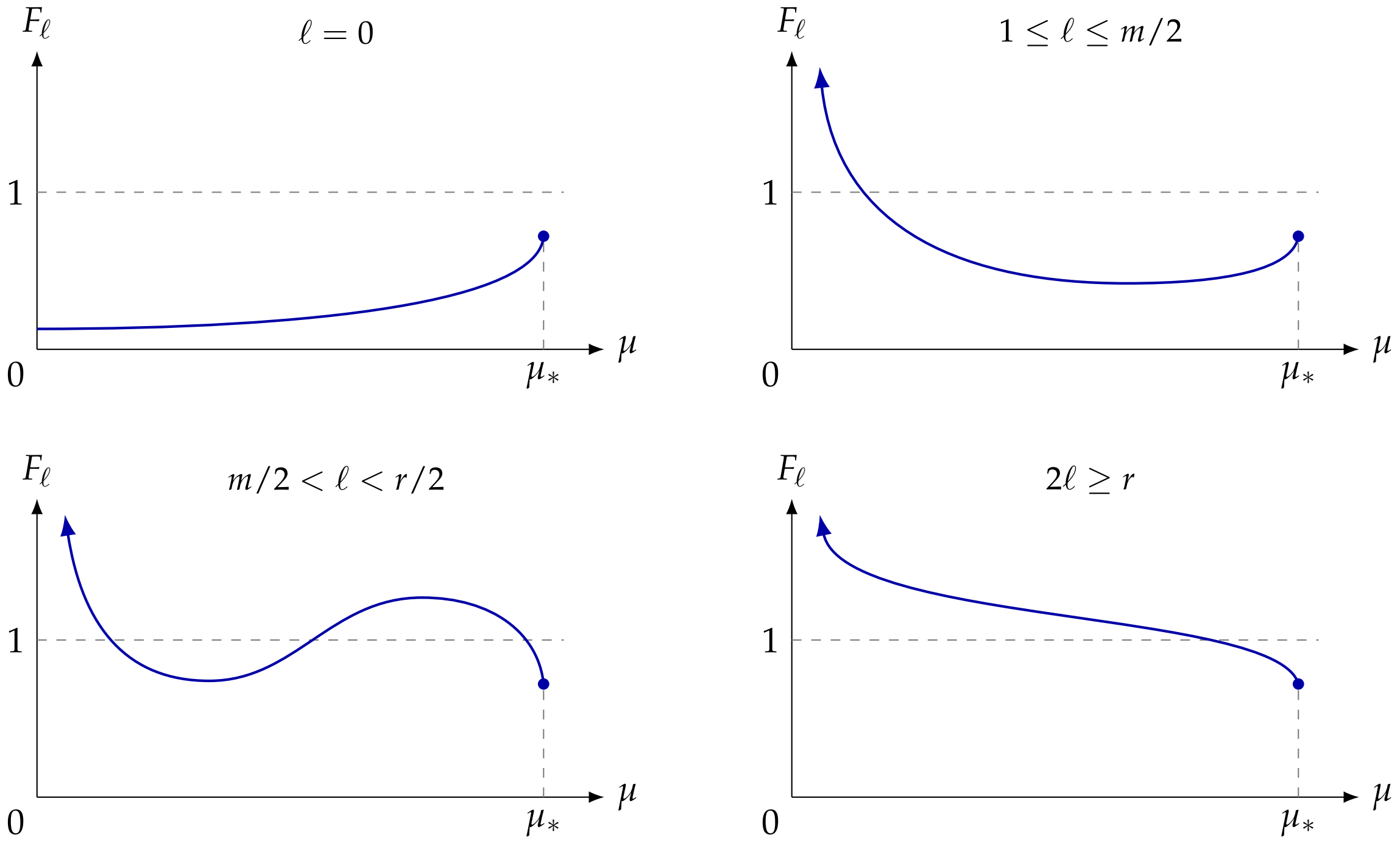

In order to help us prove Theorem~\ref{thm:schatten_approx_psmall}, we first introduce some notation and a lemma. Throughout this appendix, let $1 < p < 2$, $a_1 \geq \cdots \geq a_r > 0$, $m := \max\{j:a_j=a_1\}$, and for $u \geq a_j$ define
\[
    h_j(u) := \frac{(u-a_j)^{p-1}}{u} \qquad \text{and} \qquad \mu_* := \frac{(2-p)^{2-p}(p-1)^{p-1}}{a_1^{2-p}}.
\]
Standard calculus techniques show that the function $h_j$ is strictly increasing on $(a_j, a_j/(2-p))$ and strictly decreasing thereafter, with
\begin{align}\label{eq:max_hj_mu}
    \max_{u>a_j}\big\{h_j(u)\big\} = \frac{(2-p)^{2-p}(p-1)^{p-1}}{a_j^{2-p}} \geq \mu_*.
\end{align}
Equality holds if and only if $j \leq m$. For $0 < \mu \leq \mu_*$, denote the smaller and larger solutions of $h_j(u) = \mu$ by $L_j(\mu)$ and $U_j(\mu)$, respectively (notice in particular that $L_j(\mu) \leq a_j/(2-p) \leq U_j(\mu)$), and set $L_j(0) := \lim_{\mu\rightarrow 0^{+}} L_j(\mu) = a_j$. Define
\begin{equation}\label{eq:shape-F}
     F_0(\mu) := \sum_{j=1}^rL_j(\mu)^2 \qquad \text{and} \qquad F_\ell(\mu) := F_0(\mu) + \ell\big(U_1(\mu)^2 - L_1(\mu)^2\big)\quad \text{for} \quad 1\leq\ell\leq m.
\end{equation}
The following lemma describes many properties of these functions. In particular, it bounds the number of solutions of $F_\ell(\mu) = 1$ (which will then bound the number of solutions of Equations~\eqref{eq:schatten_p_nonlinear_equation_psmall}) and restricts the order in which $F_\ell$ can increase and decrease (these restrictions are illustrated in Figure~\ref{fig:F_ell_functions}).

\begin{lemma}\label{lem:app_shape}
    $F_0$ is strictly increasing, with
    \[
        F_0(0) = \sum_{j=1}^r a_j^2,\qquad \lim_{\mu\rightarrow 0^{+}} F_\ell(\mu) = \infty, \quad \text{and} \quad F_\ell(\mu_*) = F_0(\mu_*) \quad \text{for} \quad 1 \leq \ell \leq m.
    \]
    Furthermore, for $1 \leq \ell \leq m$, we have the following:
    \begin{itemize}
        \item[(a)] $F_\ell^\prime(\mu)$ is negative when $\mu$ is near $0$.

        \item[(b)] $F_\ell^\prime(\mu) = 0$ has at most two solutions.

        \item[(c)] The set $\{\mu : F_\ell^\prime(\mu) > 0\}$ is an interval (possibly empty).

        \item[(d)] $F_\ell(\mu) = 1$ has at most three solutions.

        \item[(e)] If $2\ell \leq m$ then $F_\ell$ does not decrease on an interval after increasing on an interval.

        \item[(f)] If $2\ell \geq r$ then $F_\ell$ is strictly decreasing.
    \end{itemize}
\end{lemma}

\begin{proof}
    The formula $h_j^\prime(u) = (u-a_j)^{p-2}\big(a_j-(2-p)u\big)/u^2$ shows that $L_j(\mu)$ strictly increases and $U_j(\mu)$ strictly decreases as $\mu$ increases. Also, $L_j(0) = a_j$, $\lim_{\mu \rightarrow 0^+}U_j(\mu) = \infty$, and $c := L_1(\mu_*) = U_1(\mu_*) = a_1/(2-p)$, proving the stated limits. We now prove claims (a--f).
    
    Define
    \[
         \beta(\mu) := \frac{-U_1(\mu)U_1^\prime(\mu)}{L_1(\mu)L_1^\prime(\mu)} \qquad \text{and} \qquad \alpha_j(\mu) := \frac{L_j(\mu)L_j^\prime(\mu)}{L_1(\mu)L_1^\prime(\mu)}
    \]
    for $m < j \leq r$. Notice that $\alpha_j(\mu) > 0$ and $\beta(\mu) > 0$, since $L_j^\prime(\mu) > 0$ and $U_1^\prime(\mu) < 0$. Our next goal is to determine the sign of $\alpha_j^\prime(\mu)$ and $\beta^\prime(\mu)$, as well as the behavior of these functions when $\mu$ approaches either endpoint of their domains.
    
    To this end, let $u_j(\mu)$ be either $L_j(\mu)$ or $U_j(\mu)$. Implicit differentiation gives
    \begin{align}\label{eq:shape_root_derivative}
        \frac{\textrm{d}}{\textrm{d}\mu}\big(u_j(\mu)^2\big) = 2u_j(\mu)u_j^\prime(\mu) = \frac{2u_j(\mu)^2(u_j(\mu)-a_j)}{\mu\big(a_j-(2-p)u_j(\mu)\big)}.
    \end{align}
    For fixed $\mu \in (0,\mu_*)$ and root $u > a$ satisfying $(u-a)^{p-1} = \mu u$, define
    \[
        z := \frac{u-a}{u} = \mu^{1/(p-1)}u^{(2-p)/(p-1)},
    \]
    and notice that (for fixed $\mu$) $z$ is strictly increasing in $u$. Let $\rho(\mu)$, $\sigma(\mu)$, and $\tau_j(\mu)$ be the values of
    \begin{align}\label{eq:aux_variable}
        \frac{1}{2} + \frac{a}{a-(2-p)u} = \frac{1}{2} + \frac{1-z}{p-1-z}
    \end{align}
    at $(a,u) = (a_1,L_1(\mu))$, $(a_1,U_1(\mu))$, and $(a_j,L_j(\mu))$, respectively. Since $L_j(\mu) < L_1(\mu)$ for $j > m$, if we define $\eta := 1/2 + 1/(p-1)$ (i.e., the value of Equation~\eqref{eq:aux_variable} at $z = 0$) then we have $3/2 < \eta < \tau_j(\mu) < \rho(\mu)$.
    Also, $U_1(\mu) > a_1/(2-p)$ gives $\sigma(\mu) < 1/2$.

    Now define $b(\mu) := \rho(\mu) + \sigma(\mu)$. The identity
    \[
        0 = \ln\left(\frac{h_1(U_1(\mu))}{h_1(L_1(\mu))}\right) = -(2-p)\int_{L_1(\mu)}^{U_1(\mu)}\frac{x-c}{x(x-a_1)}\,\textrm{d}x
    \]
    expresses $c$ as the weighted mean
    \[
        c = \frac{\int_{L_1(\mu)}^{U_1(\mu)}x\omega(x)\,\textrm{d}x}{\int_{L_1(\mu)}^{U_1(\mu)}\omega(x)\,\textrm{d}x}, \quad \text{where} \quad \omega(x) := \frac{1}{x(x-a_1)}.
    \]
    The weight $\omega(x)$ is strictly positive and decreasing. Pairing points equidistant from $(L_1(\mu) + U_1(\mu))/2$ shows that the weighted mean is strictly smaller than this midpoint, so
    \[
        b(\mu) - 1 = \frac{c}{c-L_1(\mu)} - \frac{c}{U_1(\mu)-c} = \frac{c(L_1(\mu)+U_1(\mu)-2c)}{(c-L_1(\mu))(U_1(\mu)-c)} > 0.
    \]
    In particular, $b(\mu) > 0$, so
    \begin{align}\label{ineq:sig_mu_squared}
        \sigma(\mu)^2 - \rho(\mu)^2 = \big(\sigma(\mu) - \rho(\mu)\big)b(\mu) < 0.
    \end{align}
    
    Differentiating the definitions of $\alpha_j$ and $\beta$, and using Equation~\eqref{eq:shape_root_derivative}, then gives
    \begin{align*}
        \frac{\alpha_j^\prime(\mu)}{\alpha_j(\mu)} = \frac{p-1}{(2-p)\mu}\big(\tau_j(\mu)^2-\rho(\mu)^2\big) \qquad \text{and} \qquad \frac{\beta^\prime(\mu)}{\beta(\mu)} = \frac{p-1}{(2-p)\mu}\big(\sigma(\mu)^2-\rho(\mu)^2\big).
    \end{align*}
    It follows that $\alpha_j^\prime(\mu) < 0$ and (by also using Inequality~\eqref{ineq:sig_mu_squared}) that $\beta^\prime(\mu) < 0$. Furthermore, we have $\lim_{\mu \rightarrow 0^+}(L_j(\mu)-a_j)/(\mu a_j)^{1/(p-1)} = 1$, and since $h_1^\prime(c) = 0 > h_1^{\prime\prime}(c)$, Taylor expansion about $c$ gives
    \begin{align}\label{eq:limit_U1L1}
        \lim_{\mu \rightarrow \mu_*^-}\frac{U_1(\mu)-c}{c-L_1(\mu)} = 1.
    \end{align}
    Plugging these limits into Equation~\eqref{eq:shape_root_derivative} gives
    \begin{align}
        \lim_{\mu \rightarrow 0^+}\alpha_j(\mu) & = \left(\frac{a_j}{a_1}\right)^{p/(p-1)} < 1, & \lim_{\mu \rightarrow \mu_*^-}\alpha_j(\mu) & = 0,\notag\\\label{eq:alpha_beta_limits}
        \lim_{\mu \rightarrow 0^+}\beta(\mu) & = \infty, & \lim_{\mu \rightarrow \mu_*^-}\beta(\mu) & = 1.
    \end{align}
    In particular, $0 < \alpha_j(\mu) < 1 < \beta(\mu)$ (see Figure~\ref{fig:alpha_beta_functions}).

    \begin{figure}[htb]
        \centering
        \begin{tikzpicture}[x=9.3cm,y=2.75cm,>=Latex]
            \draw[->,line width=0.65pt] (0,0) -- (1.10,0) node[right] {$\mu$};
            \draw[->,line width=0.65pt] (0,0) -- (0,2.40);
            \node[below left] at (0,0) {$0$};
            \draw[gray,dashed,thin,name path=level] (0,1) -- (1.02,1);
            \node[left] at (0,1) {$1$};
        
            \draw[blue!80!black,opacity=0.8,line width=1.15pt,] (0,0.75) .. controls (0.45,0.7) and (0.80,0.10) .. (1.00,0);
            \draw[blue!35!black,line width=1.15pt,<-] (0.045,2.34) .. controls (0.09,1.4) and (0.24,1.35) .. (0.5,1.3) .. controls (0.95,1.2) and (1,1) .. (1.00,1.00);
        
            \node[anchor=west,font=\small] at (0.072,2.2) {$\displaystyle\lim_{\mu\rightarrow0^{+}}\beta(\mu) = \infty$};
        
            \draw[gray,dashed,thin] (1,0) -- (1,1);
            \filldraw[fill=white,draw=blue!80!black,draw opacity=0.8,line width=1.15pt] (1,0) circle[radius=2pt];
            \filldraw[fill=white,draw=blue!80!black,draw opacity=0.8,line width=1.15pt] (0,0.75) circle[radius=2pt];
            \filldraw[fill=white,draw=blue!35!black,line width=1.15pt] (1,1) circle[radius=2pt];
            \node[below=3pt] at (1,0) {$\mu_*$};
            \node[anchor=west,font=\small,blue!80!black,opacity=0.8] at (0.4,0.64) {$\alpha_j(\mu)$};
            \node[anchor=west,font=\small,blue!35!black] at (0.45,1.43) {$\beta(\mu)$};
            \node[anchor=south west,font=\small,blue!80!black,opacity=0.8] at (1.01,0.02) {$\displaystyle \lim_{\mu\rightarrow\mu_*^-}\alpha_j(\mu) = 0$};
            \node[anchor=east,font=\small,blue!80!black,opacity=0.8] at (-0.02,0.71) {$\displaystyle \lim_{\mu\rightarrow 0^{+}}\alpha_j(\mu) = \left(\frac{a_j}{a_1}\right)^{\frac{p}{p-1}}$};
            \node[anchor=west,font=\small,blue!35!black] at (1.01,1) {$\displaystyle \lim_{\mu\rightarrow\mu_*^-}\beta(\mu) = 1$};
        \end{tikzpicture}
        \caption{A schematic illustration of the shapes of the graphs of $\alpha_j(\mu)$ and $\beta(\mu)$. Both functions are strictly decreasing.}\label{fig:alpha_beta_functions}
    \end{figure}
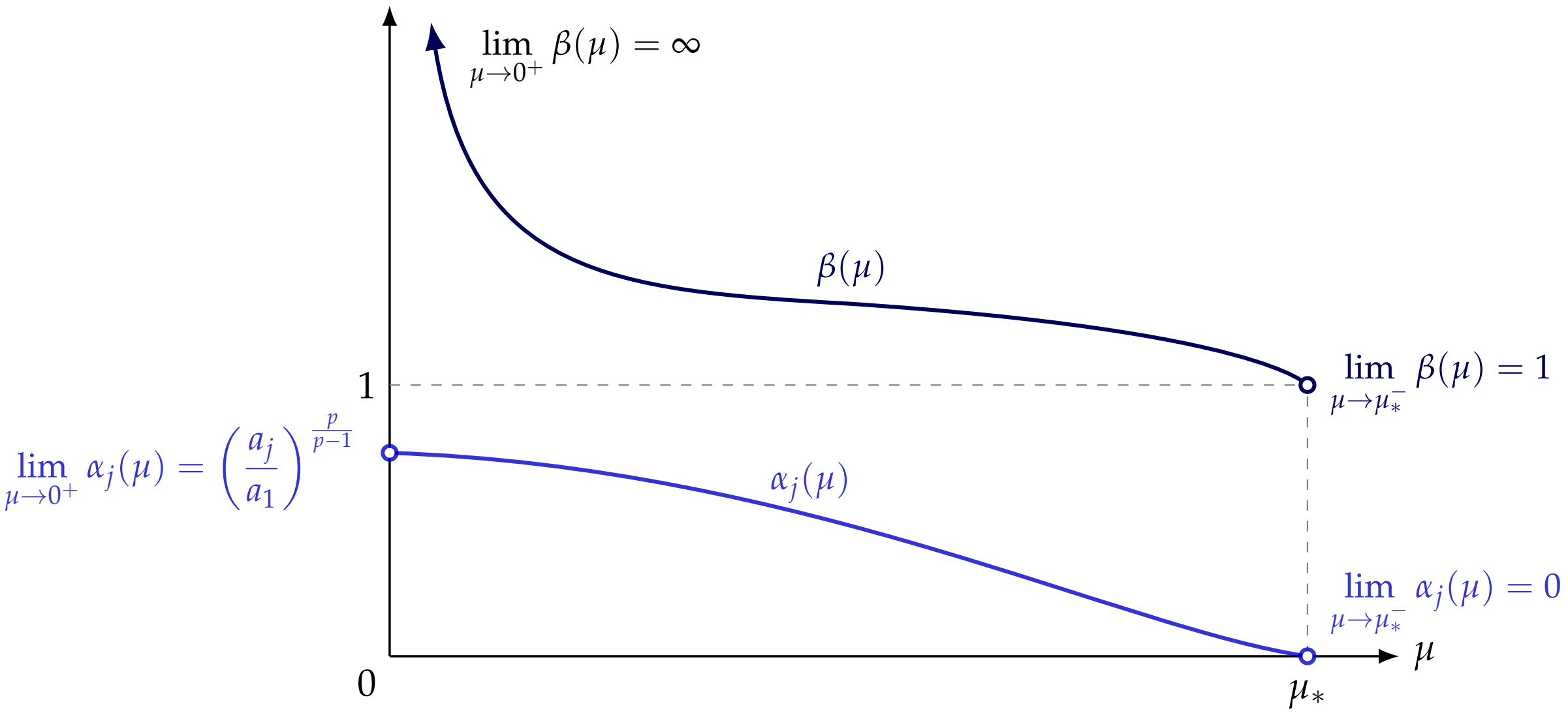
    
    We next claim that $\alpha_j(\mu)$ is strictly concave as a function of $\beta(\mu)$. That is, if we define $\widehat{\alpha}_j(t)$ for $t > 1$ by $\widehat{\alpha}_j(\beta(\mu)) = \alpha_j(\mu)$, then we claim that $\widehat{\alpha}_j(t)$ is strictly concave. To work towards proving this claim, notice that differentiating the definitions of $\rho(\mu)$, $\sigma(\mu)$, and $\tau_j(\mu)$ and using Equation~\eqref{eq:shape_root_derivative} gives
    \begin{align}\label{eq:shape_ode}
        x^\prime(\mu) & = \frac{p-1}{(2-p)\mu}\psi\big(x(\mu)\big)
    \end{align}
    for $x(\mu) \in \{\rho(\mu),\sigma(\mu),\tau_j(\mu)\}$, where 
    \[
        \psi(x) := (x-\eta)\left(x-\frac{1}{2}\right)\left(x-\frac{3}{2}\right).
    \]

    Define
    \[
        e(\mu) := 3b(\mu) - 2\eta - 4 \qquad \text{and} \qquad q_\mu(x) := 6b(\mu)x^2 + 2b(\mu)e(\mu)x + 2e(\mu)\rho(\mu)\sigma(\mu) + 3\eta.
    \]
    Differentiating the logarithm of $\alpha_j^\prime(\mu)/\beta^\prime(\mu)$ and using Equation~\eqref{eq:shape_ode} gives
    \begin{align}\label{eq:shape_concavity}
        \frac{\textrm{d}}{\textrm{d}\mu}\ln\left( \frac{\alpha_j^\prime(\mu)}{\beta^\prime(\mu)} \right) = \left(\frac{p-1}{(2-p)\mu}\right)\left(\frac{\tau_j(\mu)-\sigma(\mu)}{2b(\mu)(\tau_j(\mu)+\rho(\mu))}\right) q_\mu\big(\tau_j(\mu)\big).
    \end{align}
    Our goal is to show that the right-hand side of Equation~\eqref{eq:shape_concavity} is positive. Every factor on that right-hand side except $q_\mu(\tau_j(\mu))$ is positive, so we just need to show that $q_\mu(\tau_j(\mu))$ is also positive. Furthermore,
    \[
        q_\mu^\prime(x) = 2b(\mu)\big(6x+e(\mu)\big) > 0 \qquad \text{for} \qquad x \geq \eta,
    \]
    since $6x+e(\mu)\geq4\eta+3b(\mu)-4 > 0$. As $\tau_j(\mu)>\eta$, it therefore suffices to show that $q_\mu(\eta) > 0$. To prove this inequality, we split into two cases.\smallskip

    \noindent\underline{\textbf{Case 1:} $e(\mu) < 0$.} Then $\rho(\mu) > 1/2 > \sigma(\mu)$ implies $\rho(\mu)\sigma(\mu) < b(\mu)/2 - 1/4$. Substituting this bound into the definition of $q_\mu(\eta)$ gives
    \[
        q_\mu(\eta) > (2\eta+1)\left( 3(b(\mu)-1)^2 + \left(\eta + \frac{1}{2}\right)(b(\mu)-1) + \eta - \frac{1}{2} \right) > 0.
    \]
    
    \noindent\underline{\textbf{Case 2:} $e(\mu) \geq 0$.} This case is much more involved. To start, Equation~\eqref{eq:shape_ode} gives
    \begin{align}\begin{split}\label{eq:various_derivs}
        \frac{b^\prime(\mu)}{\rho^\prime(\mu)} & = 1+\frac{\psi(\sigma(\mu))}{\psi(\rho(\mu))} \qquad \text{and} \\
        \frac{1}{\rho^\prime(\mu)} \frac{\textrm{d}}{\textrm{d}\mu} \left(\frac{b^\prime(\mu)}{\rho^\prime(\mu)}\right) & = \frac{(\sigma(\mu)-\rho(\mu))\psi(\sigma(\mu))}{\psi(\rho(\mu))^2}e(\mu).
    \end{split}\end{align}
    We have $\rho^\prime(\mu) > 0$, and the coefficient of $e(\mu)$ in Equation~\eqref{eq:various_derivs} is positive. Suppose that $e(\mu_0) \geq 0$ for some $\mu_0 \in (0,\mu_*)$, and that $b^\prime(\mu_0)/\rho^\prime(\mu_0) =: \varepsilon > 0$. As long as this ratio is positive, $b(\mu)$ and hence $e(\mu)$ increase with $\mu$, so Equation~\eqref{eq:various_derivs} prevents the ratio from decreasing. It therefore remains at least $\varepsilon$ for $\mu_0 \leq \mu < \mu_*$. Integrating then gives
    \begin{align}\label{eq:b_ineq_mu}
        b(\mu) \geq b(\mu_0) + \varepsilon\big(\rho(\mu)-\rho(\mu_0)\big).
    \end{align}
    However, the definitions of $\rho(\mu)$ and $\sigma(\mu)$, together with Equation~\eqref{eq:limit_U1L1}, give
    \begin{align}\label{eq:various_limits}
        \lim_{\mu\rightarrow\mu_*^-}\rho(\mu) = \infty \qquad \text{and} \qquad \lim_{\mu\rightarrow\mu_*^-}\frac{b(\mu)}{\rho(\mu)} = 0.
    \end{align}
    Dividing Inequality~\eqref{eq:b_ineq_mu} by $\rho(\mu)$ and taking $\mu\rightarrow\mu_*^-$ gives $0 \geq \varepsilon$. We have thus shown that if $e(\mu) \geq 0$ then $b^\prime(\mu) / \rho^\prime(\mu) \leq 0$. When combined with the fact that $\psi(\rho(\mu)) > 0$, this implies
    \begin{align*}
        q_\mu(\eta) & = 2b(\mu)\left(b(\mu) + \eta - \frac{3}{2}\right)\left(b(\mu) + \eta - \frac{1}{2}\right) - 2\psi(\rho(\mu))\frac{b^\prime(\mu)}{\rho^\prime(\mu)} > 0.
    \end{align*}

    We have thus shown that $q_\mu(\eta) > 0$ in both cases. Since $\alpha_j^\prime(\mu)/\beta^\prime(\mu) > 0$, Equation~\eqref{eq:shape_concavity} shows that this ratio is strictly increasing with $\mu$. The chain rule now gives
    \[
        \left.\frac{\textrm{d}^2}{\textrm{d}t^2} \widehat{\alpha}_j(t)\right|_{t = \beta(\mu)} = \frac{1}{\beta^\prime(\mu)} \frac{\textrm{d}}{\textrm{d}\mu} \left( \frac{\alpha_j^\prime(\mu)}{\beta^\prime(\mu)} \right) < 0,
    \]
    proving the desired strict concavity of $\widehat{\alpha}_j(t)$.

    With all of that taken care of, we are finally in a position to fairly quickly prove parts (a--f) of the lemma. Since $L_j(\mu) = L_1(\mu)$ for $1 \leq j \leq m$, differentiating both sides of Equation~\eqref{eq:shape-F} gives
    \[
        \frac{F_\ell^\prime(\mu)}{2L_1(\mu)L_1^\prime(\mu)} = G_\ell\big(\beta(\mu)\big),
    \]
    where (for $1 \leq \ell \leq m$ and $t > 1$)
    \[
        G_\ell(t) := m-\ell(1+t) + \sum_{j=m+1}^r\widehat{\alpha}_j(t).
    \]
    Since $\widehat{\alpha}_j(t)$ is strictly concave, $G_\ell(t)$ is strictly concave when $m < r$ and it is affine with negative slope when $m = r$. Its endpoint limits are
    \[
        \lim_{t \rightarrow \infty}G_\ell(t) = -\infty \qquad \text{and} \qquad \lim_{t \rightarrow 1^+}G_\ell(t) = m - 2\ell.
    \]
    It follows that $G_\ell(t) = 0$ has at most two solutions and that the set of values of $t$ for which $G_\ell(t) > 0$ is an interval (possibly empty). Since $\beta^\prime(\mu) < 0$ and $2L_1(\mu)L_1^\prime(\mu) > 0$, these properties
    give (a), (b), and (c) of the lemma. Rolle's theorem then gives (d).

    If $2 \ell \leq m$ then $\lim_{t \rightarrow 1^+}G_\ell(t) \geq 0$. Concavity implies that whenever $G_\ell(t_0) > 0$, we also have $G_\ell(t) > 0$ for $1 < t < t_0$. Because $\beta(\mu)$ decreases as $\mu$ increases, $F_\ell^\prime(\mu)$ cannot become negative after becoming positive, which proves (e). Finally, $t > 1$ and $\widehat{\alpha}_j(t) < 1$ give
    \[
        G_\ell(t) < m - 2\ell + (r-m) = r - 2\ell.
    \]
    It follows that $F_\ell^\prime(\mu) < 0$ whenever $2\ell \geq r$, proving (f).
\end{proof}

With this lemma in hand, we can now prove Theorem~\ref{thm:schatten_approx_psmall}.

\begin{proof}[Proof of Theorem~\ref{thm:schatten_approx_psmall}.]
    Assume that $\sum_{j=1}^r v_j^2 < 1$, since the $\sum_{j=1}^r v_j^2 = 1$ case is trivial, and assume that $r \geq 2$, since the $r = 1$ case is handled by Proposition~\ref{prop:r1_case_svd}. Define $\ba = (a_1, a_2, \ldots, a_r) := (v_1, v_2, \ldots, v_r)$ and observe that $a_r > 0$. By Theorem~\ref{thm:sing_val_restrictions}, we can choose a sorted minimizer $\bw = (w_1, w_2, \ldots, w_r, 0, 0, \ldots, 0) \in \cS_r$ satisfying $w_j \geq a_j$ for every $1 \leq j \leq r$.
    
    Set $s_j := w_j^2$ and $\phi_j(s) := (\sqrt{s}-a_j)^p$ for $s \geq a_j^2$ and $1 \leq j \leq r$. Taking the $p$-th power and dropping the constant tail error reduces the problem to minimizing $\sum_{j=1}^r \phi_j(s_j)$ subject to the constraints $\sum_{j=1}^r s_j = 1$ and $s_j \geq a_j^2$ for all $j$. We claim that, at a minimizer, we actually have $s_j > a_j^2$ for all $j$. To see this, notice that $s_k > a_k^2$ for \emph{some} $k$ because $\sum_{j=1}^r a_j^2 < 1$. Now suppose that $s_j = a_j^2$ for some $j$. Then transferring a small $\varepsilon > 0$ from $s_k$ to $s_j$ has directional derivative
    \[
        \phi_j^\prime(a_j^2) - \phi_k^\prime(s_k) = 0 - \phi_k^\prime(s_k) < 0,
    \]
    contradicting minimality. Lagrange multipliers therefore give a scalar $\mu > 0$ such that
    \begin{equation}\label{eq:stationarity}
        \phi_j^\prime(w_j^2) = \frac{p(w_j-a_j)^{p-1}}{2w_j} = \frac{p\mu}{2}
    \end{equation}
    for all $1 \leq j \leq r$, which is exactly Equation~\eqref{eq:schatten_p_nonlinear_equation_psmall}.
    
    We claim that every solution of the system of equations~\eqref{eq:schatten_p_nonlinear_equation_psmall} has $0 < \mu \leq \mu_*$. Indeed, if $\mu = 0$ then $w_j = a_j$ for all $1 \leq j \leq r$, contradicting $\sum_{j=1}^r a_j^2 < 1$. If $\mu > 0$ then $\mu = h_1(w_1) \leq \mu_*$ by Equation~\eqref{eq:max_hj_mu}. We first characterize the solutions that have
    $0 < \mu < \mu_*$. To this end, define
    \[
        g_\mu(y) := y - (\mu y)^{1/(p-1)}
    \]
    so that $a_j = g_\mu(w_j)$. Its derivative
    \[
        g_\mu^\prime(y) = 1 - \left(\frac{\mu^{1/(p-1)}}{p-1}\right) y^{(2-p)/(p-1)}
    \]
    has exactly one root, denoted by $b_*(\mu)$. It follows that $g_\mu(y)$ is strictly increasing below $b_*(\mu)$ and strictly decreasing above it, so $L_j(\mu) < b_*(\mu) < U_j(\mu)$ for $1 \leq j \leq r$.
    
    Let $\ell$ be the maximum index for which $w_\ell = U_\ell(\mu)$, so that $w_\ell > b_*(\mu)$ and $w_j = L_j(\mu) < b_*(\mu)$ when $j > \ell$. (If no such index exists then set $\ell = 0$ and note that $w_j = L_j(\mu)$ for all $1 \leq j \leq r$.) Since $w_j \geq w_\ell$ for $j < \ell$, we must have $w_j = U_j(\mu)$ for $j < \ell$ as well. For $j \leq \ell$, since $w_j \geq w_\ell$ we must have
    \[
        a_j = g_\mu(w_j) \leq g_\mu(w_\ell) = a_\ell.
    \]
    But $a_j \geq a_\ell$ by hypothesis, so we actually have $a_1 = a_2 = \cdots = a_\ell$ and $w_1 = w_2 = \cdots = w_\ell = U_1(\mu)$. Since $m = \max\{j : a_j = a_1\}$, we have $\ell \leq m$. We have thus shown that every sorted solution $\bw$ of the system of equations~\eqref{eq:schatten_p_nonlinear_equation_psmall} has the form
    \begin{align}\label{eq:ordered_branches}
        \bw(\mu,\ell) := (\underbrace{U_1(\mu),\ldots,U_1(\mu)}_{\ell}, L_{\ell+1}(\mu), \ldots, L_r(\mu), 0, \ldots, 0)
    \end{align}
    for some $0 \leq \ell \leq m$, and conversely every $\bw(\mu,\ell)$ satisfies the system of equations~\eqref{eq:schatten_p_nonlinear_equation_psmall} (with the possible exception of the equation $\|\bw(\mu,\ell)\|_2^2 = 1$).
    
    Since $\|\bw(\mu,\ell)\|_2^2 = F_\ell(\mu)$, the solutions of the system~\eqref{eq:schatten_p_nonlinear_equation_psmall} are exactly the vectors $\bw(\mu,\ell)$ for which $F_\ell(\mu) = 1$. Notice that, for all $0 \leq \ell < m$, we have
    \[
        F_{\ell+1}(\mu) - F_\ell(\mu) = U_1(\mu)^2 - L_1(\mu)^2 > 0,
    \]
    so (for a given value of $\mu$) at most one $0 \leq \ell \leq m$ has $F_\ell(\mu) = 1$.
    
    If, on the other hand, we have $\mu = \mu_*$, then the maximum value of $g_{\mu_*}(y)$ is $a_1$, attained at $c=a_1/(2-p)$. It follows that $w_1 = \cdots = w_m = c$. Furthermore, if we had $w_j = U_j(\mu)$ for some $j > m$ then we would have $w_j > c = w_1$, which is impossible. It follows that $w_j = L_j(\mu)$ for $j > m$. Since $L_1(\mu_*) = U_1(\mu_*) = c$, all the vectors of the form~\eqref{eq:ordered_branches} are the same as each other when $\mu = \mu_*$, regardless of the value of $\ell$, so we choose to label these vectors by $\ell = 0$.
    
    We now bound the total number of vectors $\bw(\mu,\ell)$ that have $F_\ell(\mu) = 1$.\smallskip

    \noindent\underline{\textbf{Case 1:} $F_0(\mu_*) \geq 1$.} Since $F_0(0) = \sum_{j=1}^r a_j^2 < 1$ and (by Lemma~\ref{lem:app_shape}) $F_0(\mu)$ is strictly increasing, the equation $F_0(\mu) = 1$ has exactly one solution $\mu$. If $2 \ell \geq r$, then (again, by Lemma~\ref{lem:app_shape}) $F_\ell(\mu)$ strictly decreases and $F_\ell(\mu_*) = F_0(\mu_*) \geq 1$, so the only possible solution of the equation $F_\ell(\mu) = 1$ is $\mu = \mu_*$ (if $F_0(\mu_*) = 1$, so this solution was already counted in the $\ell = 0$ subcase). On the other hand, if $2\ell < r$ then Lemma~\ref{lem:app_shape} shows that there are at most two values of $\mu$ with $0 < \mu < \mu_*$ such that $F_\ell(\mu) = 1$ (and the potential solution $F_\ell(\mu_*) = 1$ was again already counted by the $\ell = 0$ subcase). There are at most $\lfloor(r-1)/2\rfloor$ positive integers with $2\ell<r$, so the total number of different $\mu$ is no larger than
    \[
        1 + 2\left\lfloor\frac{r-1}{2}\right\rfloor \leq r.
    \]

    \noindent\underline{\textbf{Case 2:} $F_0(\mu_*) < 1$.} Then the equation $F_0(\mu) = 1$ has no solution, and each equation $F_\ell(\mu) = 1$ with $1 \leq \ell \leq m$ has at least one, because (by Lemma~\ref{lem:app_shape}) $\lim_{\mu \rightarrow 0^+}F_\ell(\mu) = \infty$ and $F_\ell(\mu_*) < 1$. For there to be additional solutions for these values of $\ell$, an increasing interval of $F_\ell(\mu)$ must be followed by a decreasing interval. Lemma~\ref{lem:app_shape} then forces $m/2 < \ell < r/2$. There are at most $\lfloor(r-m)/2\rfloor$ such integers, and each contributes at most two extra roots, so the total number of different $\mu$ is no larger than
    \[
        m + 2\left\lfloor\frac{r-m}{2}\right\rfloor \leq r.
    \]
    
    We thus see, in both of these cases, that there are at most $r$ different solutions of the system of equations~\eqref{eq:schatten_p_nonlinear_equation_psmall}. It remains to show that a global minimizer corresponds to either the smallest or largest value of $\mu$ (denoted by $\mu_-$ and $\mu_+$, respectively).
    
    At a minimizing $\bw(\mu,\ell)$ with $\mu < \mu_*$, define
    \[
        d_j := \phi_j^{\prime\prime}(w_j^2) = \frac{p(w_j-a_j)^{p-2}}{4w_j^3}\big(a_j-(2-p)w_j\big).
    \]
    Because $w_j^2 > a_j^2$ for all $1 \leq j \leq r$, the second-order necessary condition is $\sum_{i=1}^r d_ix_i^2 \geq 0$ for all vectors $\bx$ with $\sum_{i=1}^r x_i = 0$. If $w_j = L_j(\mu)$ for some $j$ then $w_j < a_j/(2-p)$, so $d_j > 0$. Similarly, if $w_j = U_j(\mu)$ for some $j$ then $w_j > a_j/(2-p)$, so $d_j < 0$. If there existed $j \neq k$ for which $w_j = U_j(\mu)$ and $w_k = U_k(\mu)$ then choosing $x_j = -x_k = 1$ and $x_i = 0$ otherwise would give $\sum_{i=1}^r d_ix_i^2 = d_j + d_k < 0$, contradicting optimality. It follows that every optimal $\bw(\mu,\ell)$ has $\ell \leq 1$.\smallskip

    \noindent\underline{\textbf{Case 1:} $\ell = 0$.} If $F_0(\mu) = 1$ then the fact that $F_0(\mu)$ is strictly increasing and has $F_\ell(\mu) \geq F_0(\mu)$ prevents there from being a larger $\widetilde{\mu}$ and value of $\widetilde{\ell}$ for which $F_{\widetilde{\ell}}(\widetilde{\mu}) = 1$. In other words, $\mu = \mu_+$. Recall that we assigned $\ell = 0$ in the case when $\mu = \mu_*$, so for the upcoming Case~2 we assume without loss of generality that $\mu < \mu_*$.\smallskip

    \noindent\underline{\textbf{Case 2:} $\ell = 1$.} Set
    \[
        s := \sum_{j=2}^r \frac{1}{d_j} > 0 \qquad \text{and} \qquad \bx := \left(-s, \frac{1}{d_2}, \ldots, \frac{1}{d_r}\right).
    \]
    Then $0 \leq d_1s^2 + s = s(d_1s + 1)$. Since $d_1 < 0$, this gives $s \leq -1/d_1$, or $\sum_{j=1}^r 1/d_j \leq 0$. Writing $w_j(\mu,1)$ for the $j$-th coordinate of $\bw(\mu,1)$, differentiating Equation~\eqref{eq:stationarity} along this branch gives
    \[
        d_j\frac{\textrm{d}}{\textrm{d}\mu}\big(w_j(\mu,1)^2\big) = \frac{p}{2}
    \]
    for all $1 \leq j \leq r$. Summing over $j$ then gives
    \begin{align}\label{eq:F1_prime_mu_final}
        F_1^\prime(\mu) = \frac{p}{2}\sum_{j=1}^r\frac{1}{d_j} \leq 0.
    \end{align}
    Lemma~\ref{lem:app_shape} tells us that there are at most three solutions $\mu$ to $F_1(\mu) = 1$. However, if there are three distinct solutions, then the second one is on an increasing interval of $F_1(\mu)$, so Inequality~\eqref{eq:F1_prime_mu_final} tells us that the optimal $\mu$ is either the first or last solution.
    
    If the optimal $\mu$ is the first solution then $F_0(\mu) < F_1(\mu) = 1$. At every smaller $\widetilde{\mu}$, monotonicity of $F_0(\mu)$ and the absence of a smaller solution of $F_1(\mu) = 1$ give
    \[
        F_0(\widetilde{\mu}) < 1 < F_1(\widetilde{\mu}) \leq F_\ell(\widetilde{\mu})
    \]
    for all $1 \leq \ell \leq m$, so $\mu = \mu_-$.
    
    If the optimal $\mu$ is the last solution but not the first, then an increasing interval of $F_1$ is followed by a decreasing interval. Applying Lemma~\ref{lem:app_shape} with $\ell = 1$ shows that $2 > m$, so $m = 1$. After this $\mu$, $F_1$ strictly decreases, so $F_1(\mu_*) = F_0(\mu_*) < 1$. Since $F_0$ increases and $F_0(\mu_*) < 1$, the equation $F_0(\mu) = 1$ has no solution, and since $m = 1$ there are no further choices of $\ell$. It follows that $\mu = \mu_+$, which completes this case and the proof.
\end{proof}
\end{document}